\documentclass[reqno, 11pt, a4paper]{amsart}
\usepackage{amsfonts}
\usepackage{graphicx}
\usepackage{amscd,color}
\usepackage{amsmath}
\usepackage{amssymb}
\usepackage{mathtools}
\usepackage{mathabx}

\usepackage{eucal}
\usepackage{subfig}
\usepackage[pdftex]{hyperref}

\usepackage[T1]{fontenc}
\usepackage[utf8]{inputenc}
\usepackage[english]{babel}

\usepackage{cancel}

\newtheorem{theoremletter}{Theorem}

\def\<{\left\langle}
\def\>{\right\rangle}

\newtheorem{teorema}{Theorem}[section]
\newtheorem{proposicao}[teorema]{Proposition}
\newtheorem{corolario}[teorema]{Corollary}

\newtheorem{definicao}[teorema]{Definition}
\newtheorem{observacao}[teorema]{Remark}

\newenvironment{demonstracao}[1][Proof]{\noindent\textbf{#1:} }{\ \hspace{\stretch{1}}$\square$\\}

\title[Regularity of gluing black holes and photon spheres]{On the regularity of the gluing constructions for black holes and photon spheres in static spaces}

\author[A. Freitas]{Allan Freitas}

\address[A. Freitas]{Federal University of Paraíba, Department of Mathematics, 58051-900, João Pessoa-PB, Brazil}

\address{Current address: University of São Paulo, Institute of Mathematics, Statistics and Computer Science,  05508-090, São Paulo-SP, Brazil}

\email{\href{mailto: allan@mat.ufpb.br}{allan@mat.ufpb.br}; \href{mailto: allan.freitas@academico.ufpb.br}{allan.freitas@academico.ufpb.br}; \href{mailto: allan.freitas@ime.usp.br}{allan.freitas@ime.usp.br}}

\author[E. Rodrigues]{Ernesto Rodrigues}
\address[E. Rodrigues]{Federal University of Paraíba, Department of Mathematics, 58051-900, João Pessoa-PB, Brazil}

\email{\href{mailto: dota.jp13@gmail.com}{ dota.jp13@gmail.com}}


\thanks{$^\ast$Corresponding author.}

\begin{document}

\begin{abstract}
We study the regularity of the gluing constructions of Bunting and Masood-ul-Alam (for black holes) and of Cederbaum and Galloway (for photon spheres), which are central in the uniqueness theory of static black holes and photon spheres and whose regularity across the gluing hypersurface is usually only checked up to class $C^{1,1}$. Working directly with the static vacuum equations in Fermi coordinates, we show that, in every dimension $n\geq3$, the doubling of a static vacuum system across its horizon and the gluing of two static vacuum systems along isometric photon spheres are of class $C^\infty$ across the gluing hypersurface. Finally, we show that the argument at the horizon extends to a cosmological constant, to Einstein--scalar fields with an arbitrary potential and to electrostatic Einstein--Maxwell systems.
\end{abstract}

\maketitle

\section{Introduction}

A \emph{static vacuum system} is a triple $(M^n,g,N)$, $n\geq 3$, where $(M,g)$ is a Riemannian manifold and $N$ is a smooth function on $M$, the \emph{static potential} (or lapse), satisfying
\[
\nabla^2N=N\,\text{Ric},\qquad \Delta N=0 .
\]
These are precisely the equations saying that the Lorentzian metric $-N^2dt^2+g$ on $\mathbb{R}\times\{N>0\}$ solves the vacuum Einstein equations. The basic example is the Schwarzschild system of mass $m>0$,
\[
g_m=\Big(1-\frac{2m}{r^{n-2}}\Big)^{-1}dr^2+r^2g_{\mathbb{S}^{n-1}},\qquad N_m=\sqrt{1-\frac{2m}{r^{n-2}}},\qquad r^{n-2}\geq 2m,
\]
whose boundary $\{N_m=0\}$ is the (time-symmetric slice of the) event horizon, and which contains the distinguished hypersurface $\{r^{n-2}=nm\}$, the \emph{photon sphere}, where light can orbit the black hole.

Uniqueness theorems for black holes are among the central results of mathematical general relativity; we refer to the surveys by Robinson \cite{Robinson09} and by Chru\'sciel, Lopes Costa and Heusler \cite{CCH} for a comprehensive account. In the static setting, the first result of this kind is due to Israel \cite{Israel}, who proved that an asymptotically flat static vacuum spacetime with a regular and connected event horizon is the Schwarzschild spacetime. In the language of static systems, the vacuum result asserts that an asymptotically flat static vacuum system whose boundary is the horizon $\{N=0\}$ is a Schwarzschild system. Israel's hypotheses were weakened by M\"uller zum Hagen, Robinson and Seifert \cite{MzHRS}, and Robinson \cite{Robinson} found a remarkably short proof based on a divergence identity; new approaches to the problem continue to appear (see, for instance, \cite{AM17, CCLdS} and the references therein). All these arguments, however, require the horizon to be connected. This assumption was removed by Bunting and Masood-ul-Alam \cite{BMuA}, who reduced the problem to the rigidity statement of the positive mass theorem by means of a conformal gluing construction, which is the starting point of the present paper. Their construction goes as follows. Since $0\leq N<1$, one may consider on two copies $M_+$ and $M_-$ of $M$ the conformal metrics
\[
\gamma_{\pm}=\Big(\frac{1\pm N}{2}\Big)^{\frac{4}{n-2}}g .
\]
The harmonicity of $N$ and $R_g=0$ imply that both metrics are scalar flat; $(M_+,\gamma_+)$ is asymptotically flat with zero mass, whereas the end of $(M_-,\gamma_-)$ can be compactified by adding one point $p_\infty$. The two pieces are then glued along the horizon $\Sigma=\{N=0\}$, which is totally geodesic for $g$ and along which the two conformal factors and their normal derivatives match. The outcome is a complete, scalar flat manifold $(\widetilde M,\gamma)$, $\widetilde M=M_+\cup\Sigma\cup M_-\cup\{p_\infty\}$, with a single asymptotically flat end of zero mass. The rigidity part of the positive mass theorem then forces $\gamma$ to be flat, hence $g$ to be conformally flat, and the conclusion follows. The original argument was carried out for $n=3$; see \cite{Hwang, GIS} for higher dimensions.

Photon surfaces were introduced, to our knowledge, by Claudel, Virbhadra and Ellis \cite{CVE}, as a geometric generalization of the photon sphere $\{r=3m\}$ of the Schwarzschild spacetime: a photon surface is a hypersurface with the property that every null geodesic initially tangent to it remains tangent to it, and the timelike photon surfaces are precisely the totally umbilic timelike hypersurfaces of the spacetime \cite[Theorem II.1]{CVE}. In a static spacetime, following Cederbaum \cite{Ced}, a photon sphere is a timelike photon surface on which the lapse is constant on each time slice; the basic example is the hypersurface $\{r^{n-2}=nm\}$ of the Schwarzschild spacetime, along which light can orbit the black hole. A uniqueness theorem for photon spheres in static vacuum asymptotically flat spacetimes was obtained by Cederbaum \cite{Ced}, in the spirit of Israel's proof, and then by Cederbaum and Galloway \cite{CG} without the connectedness assumption. The idea in \cite{CG} is again a gluing: to each connected component of the photon sphere one attaches a neck of a Schwarzschild system of suitable mass, namely the region between its horizon and its photon sphere. One thus obtains a static vacuum system whose boundary is a horizon, to which the doubling of Bunting and Masood-ul-Alam applies. This strategy has since been extended to higher dimensions and to equipotential photon surfaces; see \cite{CCLdS, CGequi} and the references therein.

Both constructions produce objects that are smooth away from the gluing hypersurfaces and from the point $p_\infty$, but whose regularity at those places is not evident from the construction. On each side of a gluing hypersurface the data are smooth up to the boundary, and what the matching conditions give for free is that the glued metric is of class $C^{1,1}$; this is the regularity verified in \cite{CG} across the photon sphere gluing surfaces. On the other hand, the positive mass theorem of Schoen and Yau \cite{SY} and of Witten \cite{Witten} is a statement about smooth metrics, so the last step of the arguments above appeals to the rigidity case of a positive mass theorem under weak regularity assumptions: the one proved by Bartnik \cite{Bartnik}, as in \cite{BMuA, CG}, or, more recently, the one of Lee and LeFloch \cite{LeeLeFloch}, which allows metrics with even lower regularity. In higher dimensions, and for the generalizations mentioned above, keeping track of which low regularity positive mass theorem is available becomes a nontrivial part of each uniqueness proof.

This raises a natural question, which is the subject of this paper: \emph{how regular are the glued metric and the glued static potential across the gluing hypersurfaces?} A posteriori the answer is clear, since the final object turns out to be built from Schwarzschild systems; but this conclusion relies on the uniqueness theorem itself, whose proof uses the gluing. The point is to decide the question a priori, using only the static equations on each side.

\subsection*{Main results}
We answer this question by a direct and elementary analysis of the static vacuum equations in Fermi coordinates around the gluing hypersurface. Throughout, static vacuum systems with boundary are assumed to be smooth up to the boundary, and smoothness of a glued object refers to the differentiable structure defined by the orthogonal geodesics (see Section 2).

\begin{theoremletter}\label{thm:A}
Let $(M_+^n,g_+,N_+)$, $n\geq 3$, be a static vacuum system with horizon boundary $\partial M_+=N_+^{-1}(0)$, and let $(M,g,N)$ be its doubling across $\partial M_+$, where $g$ equals $g_+$ on both copies and $N$ equals $N_+$ on one copy and $-N_+$ on the other. Then $g$ and $N$ are of class $C^\infty$ on $M$, and $(M,g,N)$ is a static vacuum system without boundary.
\end{theoremletter}

\begin{theoremletter}\label{thm:B}
Let $(M_\pm^n,g_\pm,N_\pm)$, $n\geq 3$, be static vacuum systems with $N_\pm>0$, and let $\Sigma_\pm\subset\partial M_\pm$ be photon spheres. Assume that $\phi:\Sigma_+\to\Sigma_-$ is an isometry with $N_-\circ\phi=N_+$ on $\Sigma_+$, and that the normal derivatives of $N_\pm$ along $\Sigma_\pm$, with respect to consistently oriented unit normals, are nonnegative. Then the metric $g$ and the potential $N$ obtained by gluing along $\phi$ are of class $C^\infty$ across $\Sigma$.
\end{theoremletter}

Both theorems apply directly to the constructions described above. Since $N=0$ on the horizon, the conformal factor $\big(\frac{1+N}{2}\big)^{\frac{4}{n-2}}$ is smooth and positive in a neighbourhood of it, so Theorem \ref{thm:A} shows that the Bunting--Masood-ul-Alam metric $\gamma=\big(\frac{1+N}{2}\big)^{\frac{4}{n-2}}g$ is smooth across the horizon. Likewise, the attachment of Schwarzschild necks to the components of a photon sphere in \cite{CG} satisfies the hypotheses of Theorem \ref{thm:B}, so the resulting static vacuum system is smooth across the gluing hypersurfaces (see Remark \ref{necks}). Consequently, in both constructions the gluing hypersurfaces require no low regularity version of the positive mass theorem, and the only remaining point to be examined is the point $p_\infty$ added in the compactification.

The mechanisms behind Theorems \ref{thm:A} and \ref{thm:B} are different. Along a horizon the static equations degenerate, since $N$ vanishes there, and we replace the usual Cauchy problem by a parity argument: an induction on the Taylor coefficients in the distance $s$ to the horizon shows that $N$ is odd and $g$ is even in $s$ to infinite order. The same induction shows that the induced metric and the surface gravity of the horizon determine every normal derivative of $g$ and $N$. This is done in Section \ref{sec:horizons}. Along a photon sphere, instead, $N$ is positive and the static equations are in normal form with respect to $s$, so all normal derivatives are determined by the Cauchy data; the point is that, for a photon sphere, these data are in turn determined by its intrinsic geometry and by the value of $N$. In particular, we recover by a local computation the identities of \cite{Ced, CG} relating the mean curvature, the scalar curvature of the photon sphere and the normal derivative of $N$. This is done in Section \ref{sec:photon}. The direct computations of low order, which give explicit formulas for the first normal derivatives, are collected in Appendix \ref{app:low}.

The parity argument at the horizon relies only on the structure of the static equations near $\{N=0\}$, and it extends to static systems with matter. In Section \ref{sec:matter} we show that the doubling across a non-degenerate horizon is also of class $C^\infty$ for static systems with a cosmological constant, for Einstein--scalar fields with a smooth potential, and for electrostatic Einstein--Maxwell systems, the matter field being extended evenly across the horizon (Theorem \ref{thm:matter}). We also note that, along photon spheres, the argument of Section \ref{sec:photon} extends to these systems as well.

\subsection*{Relation to the literature}
Several results in the literature are close to Theorems \ref{thm:A} and \ref{thm:B}, and we want to be precise about how they compare.

Static vacuum metrics are real analytic, in harmonic coordinates, near every point where the lapse does not vanish \cite[Proposition 2.8]{Corvino}. The proof relies on the fact that, at such points, the static equations form an elliptic system for the metric and the lapse; this is no longer the case on the zero set of the lapse, so that at a horizon the regularity of the doubling is a different question. The result closest to Theorem \ref{thm:A} is the observation, made in the introduction of \cite{Anderson00}, that in dimension three the isometric double of a static vacuum solution which is smooth up to its horizon and complete away from it is a smooth Riemannian manifold, the lapse extending as an odd harmonic function. Related results were obtained by Chru\'sciel, who derived the smoothness of the doubling in dimension three from the smoothness of the spacetime across a non-degenerate Killing horizon \cite{Chrusciel99}, and who proved that static metrics which are smooth across the zero set of the lapse are in fact analytic there \cite{Chrusciel05}; and, in the spacetime setting, by Kr\"oncke and Petersen \cite{KP}, who showed that the expansion of a smooth vacuum metric at a non-degenerate Killing horizon is determined by the geometry of the horizon. Theorem \ref{thm:A} starts only from Riemannian data which are smooth up to the boundary on one side, and derives, in every dimension and by an elementary induction on the Taylor coefficients, that the doubling is smooth; combined with \cite{Chrusciel05}, this shows that the doubling is in fact analytic.

For positive potentials, Avalos, Cogo and Royo Abrego \cite{ACRA} recently obtained a global and refined version of the regularity result of \cite{Corvino}: a static system $(M^n,g,f)$ with $f>0$ and $(g,f)\in W^{k,q}_{loc}\times W^{k,q}_{loc}$, $k\geq2$, $q>n$, becomes smooth after pulling back by a $W^{k+1,q}_{loc}$ diffeomorphism \cite[Corollary B.1]{ACRA}. This is a consequence of a regularity theory for metrics of constant scalar curvature in terms of their Cotton tensor. Since a metric of class $C^{1,1}$ is locally of class $W^{2,q}$ for every $q$, and the static equations hold almost everywhere on a $C^{1,1}$ gluing, this result applies to the gluing along photon spheres and yields smoothness in a possibly different atlas. It does not apply at a horizon, where the potential vanishes. Compared with this approach, Theorem \ref{thm:B} is obtained by pointwise computations along the gluing hypersurface, without elliptic regularity; it gives smoothness directly in the differentiable structure of the gluing.

\subsection*{Organization}
In Section \ref{sec:prelim} we collect the formulas for the Ricci tensor and for the static equations in Fermi coordinates, and we describe the gluing and doubling of manifolds; the proofs of these formulas are given in Appendix \ref{app:collar}. Sections \ref{sec:horizons} and \ref{sec:photon} deal with static vacuum systems, at horizons and at photon spheres respectively, and Section \ref{sec:matter} extends the results at horizons to static systems with matter. Appendix \ref{app:low} contains the explicit computations of low order.

\section{Preliminaries}\label{sec:prelim}

\subsection{Fermi coordinates}\label{subsec:Fermi}

Let $(M^n,g)$ be a Riemannian manifold and let $\Sigma^{n-1}\hookrightarrow M$ be an embedded hypersurface, endowed with the induced metric. Let $y:U\subset\mathbb{R}^{n-1}\rightarrow \Sigma$ be a coordinate system around $p\in \Sigma$ and let $\nu$ be a unit vector field normal to $\Sigma$. Define
\[
z:U\times(-T,T)\rightarrow M,\qquad z(u,s)=\exp_{y(u)}(s\nu).
\]
Since $\partial_s=\nu$ along $\Sigma$ and $\partial_1,\dots,\partial_{n-1},\nu$ are linearly independent, the inverse function theorem shows that, for some $T>0$ and after shrinking $U$ if necessary, $z$ is a coordinate system on a neighbourhood of $p$ in $M$. We call $z$ a Fermi chart for $\Sigma$, and $(y^1,\dots,y^{n-1},s)$ Fermi coordinates. Since $\Sigma$ is a hypersurface, these are the semigeodesic coordinates of \cite[Example 6.43]{LeeRiem}, also known in general relativity as Gaussian normal coordinates, and when $\Sigma=\partial M$ they are the boundary normal coordinates of \cite[Example 6.44]{LeeRiem}. The next two propositions are contained in \cite[Corollary 6.42]{LeeRiem}; we include the short proof of the first one for completeness.

\begin{proposicao}\label{prop:Fermi}
In Fermi coordinates $(y^1,\dots,y^{n-1},s)$, the metric takes the form
\[
g=ds^2+g_{ab}\,dy^a\otimes dy^b,\qquad a,b=1,\dots,n-1,
\]
where $g_{ab}=g_{ab}(y^1,\dots,y^{n-1},s)$.
\end{proposicao}
\begin{demonstracao}
We need to show that $g(\partial_s,\partial_s)=1$ and $g(\partial_a,\partial_s)=0$. The integral curves of $\partial_s$ are the geodesics $s\mapsto\exp_{y(u)}(s\nu)$, so at $s=0$, where $y^1,\dots,y^{n-1}$ are the original coordinates on $\Sigma$, we have $g(\partial_s,\partial_s)=1$ and $g(\partial_s,\partial_a)=0$. Moreover, since $\nabla_{\partial_s}\partial_s=0$ and $[\partial_a,\partial_s]=0$,
\[
\partial_s\, g(\partial_s,\partial_s)=2g(\nabla_{\partial_s}\partial_s,\partial_s)=0,
\qquad
\partial_s\, g(\partial_a,\partial_s)=g(\nabla_{\partial_a}\partial_s,\partial_s)=\frac12\,\partial_a\, g(\partial_s,\partial_s)=0.
\]
\end{demonstracao}

From now on, the indices $a,b,c,\dots$ run from $1$ to $n-1$, whereas $i,j,k,\dots$ run from $1$ to $n$, where we identify $s$ with $y^n$ and write $s$ for the index $n$. Thus $g_{ss}=1$ and $g_{as}=0$, hence also $g^{ss}=1$ and $g^{as}=0$, where $(g^{ij})$ denotes the inverse matrix of $(g_{ij})$. Partial derivatives are indicated by subscripts, after a comma for tensor components: $N_i=\partial_iN$, $N_{ij}=\partial_i\partial_jN$, $g_{ab,s}=\partial_sg_{ab}$. Barred quantities, such as $\bar\Gamma^c_{ab}$ and $\widebar{\mathrm{Ric}}_{ab}$, refer to the induced metric $\bar g(s)=g_{ab}(\cdot,s)\,dy^ady^b$ on the level sets $\{s=\mathrm{const}\}$.

\begin{proposicao}[Christoffel symbols in Fermi coordinates]\label{prop:Christoffel}
In Fermi coordinates, the Christoffel symbols are
\begin{equation}\label{GammasGCC}
\Gamma_{ab}^s=-\frac{1}{2}g_{ab,s},\qquad \Gamma_{bs}^a=\frac{1}{2}g^{ac}g_{bc,s},\qquad \Gamma^a_{bc}=\bar{\Gamma}^a_{bc},\qquad \Gamma_{ss}^i=\Gamma^s_{is}=0,
\end{equation}
where $\bar{\Gamma}^a_{bc}$ denotes the Christoffel symbols of the leaf $\{s=\text{constant}\}$ with respect to the coordinates $y^1,\dots,y^{n-1}$ restricted to the leaf.
\end{proposicao}

This follows by inserting $g_{ss}=1$ and $g_{as}=0$ into the formula for the Christoffel symbols; see \cite[Corollary 6.42(b)]{LeeRiem}, or Appendix \ref{app:collar} for the computation.

\begin{proposicao}[Ricci tensor in Fermi coordinates]\label{prop:Ricci}
In Fermi coordinates, the components of the Ricci tensor are
\begin{equation}\label{eq:Ric_1}
\text{Ric}_{ss}=-\frac{1}{2}g^{ab}g_{ab,ss}-\frac{1}{4}g^{ab}_{,s}g_{ab,s},
\end{equation}
\begin{equation}\label{eq:Ric_2}
\text{Ric}_{sa}=\frac{1}{2}g^{bc}(g_{ab,cs}-g_{bc,as})+\frac{1}{2}\bar \Gamma^b_{ac}g^{cd}g_{bd,s}-\frac{1}{2}\bar \Gamma _{bc}^dg^{bc}g_{ad,s},
\end{equation}
and
\begin{equation}\label{eq:Ric_3}
\text{Ric}_{ab}=\widebar{\text{Ric}}_{ab}-\frac{1}{2}g_{ab,ss}-\frac{1}{4}g^{cd}g_{cd,s}g_{ab,s}+\frac{1}{2}g^{cd}g_{ac,s}g_{bd,s},
\end{equation}
where $\widebar{\text{Ric}}$ denotes the Ricci tensor of the leaf $\{s=\text{constant}\}$.
\end{proposicao}

These are the Riccati, Codazzi and Gauss equations of the foliation by the equidistant hypersurfaces $\{s=\text{constant}\}$: with $II_{ab}=\frac12 g_{ab,s}$ and $H=g^{ab}II_{ab}$, they read
\[
\text{Ric}_{ss}=-\partial_sH-|II|^2,\qquad \text{Ric}_{sa}=\bar\nabla^bII_{ab}-\partial_aH,\qquad \text{Ric}_{ab}=\widebar{\text{Ric}}_{ab}-\partial_sII_{ab}+2II_{ac}II^c{}_b-H\,II_{ab}.
\]
For completeness, a proof in coordinates is given in Appendix \ref{app:collar}.

\subsection{Static vacuum equations}\label{subsec:static}

\begin{definicao}\label{def:static}
A triple $(M^n,g,N)$, where $(M,g)$ is a connected Riemannian manifold and $N\in C^\infty(M)$, $N\not\equiv0$, is a \emph{static vacuum system} if
\begin{equation}\label{eq:1,2,3}
\nabla^2N=N\,\mathrm{Ric}
\end{equation}
and
\begin{equation}\label{eq:4}
\Delta N=0.
\end{equation}
When $M$ has boundary, we always assume that $g$ and $N$ are smooth up to the boundary.
\end{definicao}

Taking the trace of \eqref{eq:1,2,3} gives $\Delta N=NR$, where $R$ is the scalar curvature of $(M,g)$. By \cite[Proposition 2.3]{Corvino}, $\{N=0\}$ is a regular hypersurface, so it has empty interior. Hence, in the presence of \eqref{eq:1,2,3}, equation \eqref{eq:4} is equivalent to
\begin{equation}\label{R=0}
R=0.
\end{equation}
By the contracted second Bianchi identity, \eqref{R=0} implies
\begin{equation}\label{divRic}
\operatorname{div}\mathrm{Ric}=0.
\end{equation}

We now write these equations in Fermi coordinates. Since $(\nabla^2N)_{ij}=N_{ij}-\Gamma^k_{ij}N_k$, Proposition \ref{prop:Christoffel} shows that \eqref{eq:1,2,3} reads
\begin{align}
N\,\mathrm{Ric}_{ss}&=N_{ss},\label{eq:1_GCC}\\
N\,\mathrm{Ric}_{sa}&=N_{sa}-\frac12 g^{bc}g_{ca,s}N_b,\label{eq:2_GCC}\\
N\,\mathrm{Ric}_{ab}&=N_{ab}+\frac12 g_{ab,s}N_s-\bar\Gamma^c_{ab}N_c.\label{eq:3_GCC}
\end{align}
Taking the trace, \eqref{eq:4} becomes
\begin{equation}\label{eq:4_GCC}
N_{ss}+g^{ab}\Big(N_{ab}+\frac12 g_{ab,s}N_s-\bar\Gamma^c_{ab}N_c\Big)=0,
\end{equation}
and \eqref{R=0} becomes
\begin{equation}\label{R=0_GCC}
g^{ab}\mathrm{Ric}_{ab}+\mathrm{Ric}_{ss}=0.
\end{equation}
Finally, using Proposition \ref{prop:Christoffel} again, the $s$-component of \eqref{divRic} reads
\begin{equation}\label{dvRcs_GCC}
\mathrm{Ric}_{ss,s}+g^{ab}\mathrm{Ric}_{sa,b}-g^{ab}\bar\Gamma^c_{ab}\mathrm{Ric}_{sc}+\frac12 g^{ab}g_{ab,s}\mathrm{Ric}_{ss}-\frac12 g^{ab}g^{cd}g_{db,s}\mathrm{Ric}_{ca}=0.
\end{equation}

\subsection{Gluing manifolds along their boundaries}\label{subsec:gluing}

Let $\bar M_+^n$ and $\bar M_-^n$ be smooth manifolds with boundary, with interiors $M_+$ and $M_-$, and let $\phi:\partial M_+\to\partial M_-$ be a diffeomorphism. On the disjoint union $\bar M_+\sqcup\bar M_-$ we consider the equivalence relation generated by $p\sim\phi(p)$, $p\in\partial M_+$, and set
\[
M=(\bar M_+\sqcup\bar M_-)/\!\sim,\qquad \Sigma=\partial M_+/\!\sim\;=\partial M_-/\!\sim .
\]
We regard $\bar M_+$ and $\bar M_-$ as subsets of $M$, with $\bar M_+\cap\bar M_-=\Sigma$. The same construction applies when $\phi$ is defined only on a union of components of $\partial M_+$ \cite[Exercise 9.30]{LeeSmooth}.

\begin{figure}[h!]
    \centering
    \includegraphics[width=0.5\linewidth]{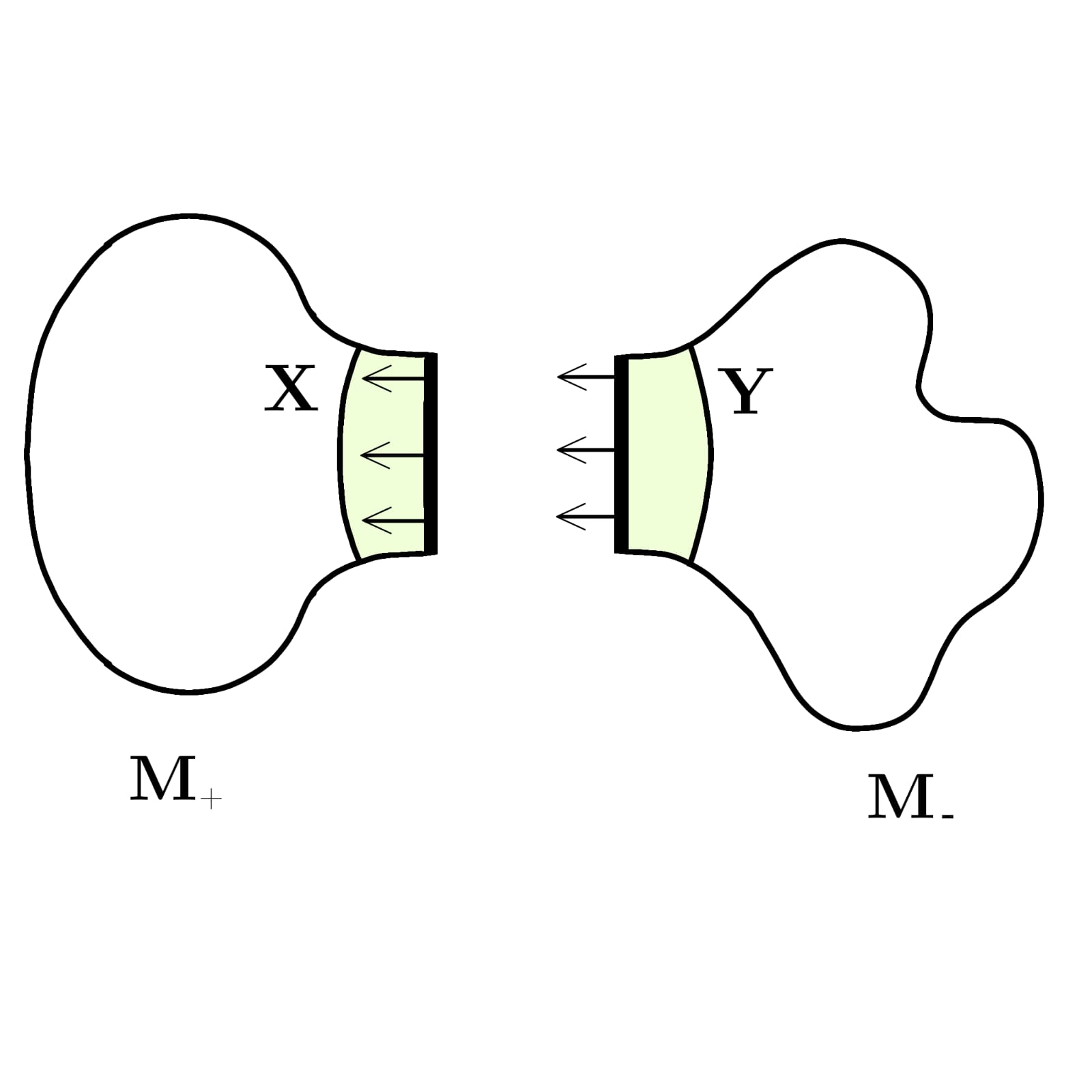}
    \caption{Gluing $\bar M_+$ and $\bar M_-$ along their boundaries by means of the transversal vector fields $X$ and $Y$.}
    \label{fig:colagem}
\end{figure}

The topology of $M$ is determined by $\phi$, but a smooth structure is not; we fix one by prescribing a transversal vector field. Let $X$ be a smooth vector field on a neighborhood of $\partial M_+$ in $\bar M_+$, transversal to $\partial M_+$ and pointing into $M_+$, and let $Y$ be a smooth vector field on a neighborhood of $\partial M_-$ in $\bar M_-$, transversal to $\partial M_-$ and pointing out of $M_-$ (see Figure \ref{fig:colagem}).

\begin{proposicao}\label{prop:gluing}
There is a unique smooth structure on $M$ such that the inclusions $\bar M_\pm\hookrightarrow M$ are smooth embeddings and the vector field $Z$, defined near $\Sigma$ by $Z=X$ on $\bar M_+$ and $Z=Y$ on $\bar M_-$, is well defined and smooth.
\end{proposicao}

\begin{demonstracao}
By the boundary flowout theorem \cite[Theorem 9.24]{LeeSmooth}, the flows of $X$ and of $-Y$ define collar neighborhoods of $\partial M_+$ in $\bar M_+$ and of $\partial M_-$ in $\bar M_-$. The proof of \cite[Theorem 9.29]{LeeSmooth}, carried out with these collars, gives a smooth structure on $M$ for which the inclusions $\bar M_\pm\hookrightarrow M$ are smooth embeddings. Explicitly, let $x:U\subset\mathbb{R}^{n-1}\to\partial M_+$ be a local parametrization and $y=\phi\circ x$. Then, for $U$ and $T>0$ small,
\[
z:U\times(-T,T)\to M,\qquad
z(u,t)=\begin{cases}\Phi^Y(y(u),t), & t\le 0,\\ \Phi^X(x(u),t), & t\ge 0,\end{cases}
\]
is a smooth chart, where $\Phi^X$ and $\Phi^Y$ denote the flows of $X$ and $Y$, and $Z=\partial_t$ in these coordinates. Thus $Z$ is well defined and smooth.

Conversely, for any smooth structure with the stated properties, $\Sigma$ is an embedded hypersurface transversal to the smooth vector field $Z$, and $z(u,t)=\Phi^Z(x(u),t)$. By the flowout theorem \cite[Theorem 9.20(d)]{LeeSmooth}, $z$ is a diffeomorphism onto an open subset of $M$ for $U$ and $T$ small. Hence every chart $z$ belongs to this structure, which is therefore unique.
\end{demonstracao}

In particular, for $p\in\partial M_+$ the tangent spaces $T_p\bar M_+$ and $T_{\phi(p)}\bar M_-$ are identified through the linear isomorphism $\psi$ given by $\psi|_{T_p\partial M_+}=d\phi_p$ and $\psi(X_p)=Y_{\phi(p)}$.

\subsection{Gluing via the orthogonal geodesics}\label{subsec:orthogonal}

Suppose now that $\bar M_+$ and $\bar M_-$ carry Riemannian metrics $g_+$ and $g_-$, and let $g$ be the metric on $M\setminus\Sigma$ given by $g_\pm$ on $M_\pm$. In the charts $z$ of Proposition \ref{prop:gluing}, $g$ extends to a continuous metric on $M$ if and only if $\phi$ is an isometry and, for every $p\in\partial M_+$ and $v\in T_p\partial M_+$,
\[
|X_p|_{g_+}=|Y_{\phi(p)}|_{g_-}
\qquad\text{and}\qquad
g_+(X_p,v)=g_-\big(Y_{\phi(p)},d\phi_p(v)\big).
\]

The metrics themselves provide a natural choice of $X$ and $Y$ for which the last two conditions hold automatically. Let $\nu$ be the unit normal to $\partial M_+$ pointing into $M_+$, and $\mu$ the unit normal to $\partial M_-$ pointing out of $M_-$. We let $X$ be the velocity field of the normal geodesics $t\mapsto\exp_p(t\nu)$, $p\in\partial M_+$, $0\le t<T$, and $Y$ that of $t\mapsto\exp_q(t\mu)$, $q\in\partial M_-$, $-T<t\le0$. In other words, $X$ and $Y$ are the fields $\partial_s$ of the Fermi coordinates of $\partial M_+$ and $\partial M_-$, with $s\ge0$ on $M_+$ and $s\le0$ on $M_-$. The charts $z$ are then Fermi coordinates on both sides, with $t=s$, and $g$ is continuous if and only if $\phi$ is an isometry. We refer to this construction as gluing \emph{via the orthogonal geodesics}. For instance, the doubling of \cite{BMuA} across a horizon is the double of $\bar M$ \cite[Example 9.32]{LeeSmooth}: here $\bar M_+=\bar M_-=\bar M$, $\phi=\mathrm{Id}$ and $\mu=-\nu$, so that the chart $z$ is given by Fermi coordinates on one side and their reflection $s\mapsto -s$ on the other. The gluing of \cite{CG} at photon spheres corresponds to $\phi$ being an isometry between a photon sphere and the boundary of a Schwarzschild neck.

With this choice, regularity across $\Sigma$ is checked in Fermi coordinates. Let $f_\pm\in C^\infty(\bar M_\pm)$ and let $f$ be the function on $M$ given by $f_\pm$ on $\bar M_\pm$. Then $f$ is of class $C^k$ if and only if all partial derivatives of $f_+$ and $f_-$ of order at most $k$ coincide on $\Sigma$, that is, at $s=0$. Since tangential derivatives of functions that coincide along $\Sigma$ also coincide, it is enough to check that $\partial_s^jf_+=\partial_s^jf_-$ at $s=0$ for $j\le k$; if this holds for every $j$, then $f$ is smooth. The same applies componentwise to tensor fields, such as the components $g_{ij}$ of the metric in Fermi coordinates.

\subsection{Doubling}\label{subsec:doubling}

Let $(\bar M_+,g_+)$ be a Riemannian manifold with boundary. We double it along its boundary via the orthogonal geodesics, as in Section \ref{subsec:orthogonal}, taking $\bar M_-=\bar M_+$ and $g_-=g_+$, and we call the resulting $(M,g)$ the \emph{double} of $(\bar M_+,g_+)$. In this case $\phi$ is the identity of $\partial M_+$, which is an isometry, so $g$ is continuous. Moreover, $\mu=-\nu$ and $y=x$, so that, writing $\tilde x(u,s)=\Phi^X(x(u),s)$ and $\tilde y(u,s)=\Phi^Y(y(u),s)$ for the two halves of the chart $z$, we have $\tilde x(u,s)=\tilde y(u,-s)$ for every $u\in U$ and $s\in[0,T)$.

We want to determine the differentiability class of the function $f$ on $M$ defined by
\[
f=\begin{cases}
    f_+ & \text{on } \bar M_+,\\
    f_-=f_+ & \text{on } \bar M_-,
\end{cases}
\]
where $f_+\in C^\infty(\bar M_+)$. We work in Fermi coordinates of the boundary. Let $q=\tilde x(u,0)=\tilde y(u,0)\in\Sigma$. Then
\[
f\circ\tilde x(u,0)=f_+(q)=f_-(q)=f\circ\tilde y(u,0),
\]
so $f$ is continuous, and differentiating in $u$,
\[
\frac{\partial}{\partial u^a}\big(f\circ\tilde x\big)(u,0)=\frac{\partial}{\partial u^a}\big(f\circ\tilde y\big)(u,0).
\]
On the other hand, $f_-=f_+$ implies that
\[
f\circ\tilde x(u,s)=f\circ\tilde y(u,-s),
\]
which in turn implies that
\[
\frac{\partial}{\partial s}\big(f\circ\tilde x\big)(u,0)=-\frac{\partial}{\partial s}\big(f\circ\tilde y\big)(u,0).
\]
Therefore $f$ is of class $C^1$ if and only if $\partial_sf_+=0$ on $\Sigma$. Proceeding in the same way with higher derivatives, and analysing similarly the function
\[
h=\begin{cases}
    h_+ & \text{on } \bar M_+,\\
    h_-=-h_+ & \text{on } \bar M_-,
\end{cases}
\]
where $h_+\in C^\infty(\bar M_+)$, we obtain the rule below. The same applies componentwise to tensor fields in Fermi coordinates; for instance, the components of $g$ are $g_{ss}=1$, $g_{as}=0$ and the even extensions of the components $g_{ab}$ of $g_+$.

\begin{proposicao}\label{prop:paridade}
Let $(\bar M_+^n,g_+)$ be a Riemannian manifold with boundary, and let $(M,g)$ be its double via the orthogonal geodesics. Let $f_+,h_+\in C^\infty(\bar M_+)$, and let $f$ and $h$ be their extensions to $M$ given by $f=f_+$ on both copies of $\bar M_+$, and $h=h_+$ on the first copy and $h=-h_+$ on the second one. Let $k$ be a positive integer. Then:
\begin{enumerate}
    \item $f$ is continuous, and it is of class $C^{2k}$ if and only if, in Fermi coordinates of $\partial M_+$, $\partial_s^{2j-1}f_+\big|_{s=0}=0$ for every $j\in\{1,\dots,k\}$;
    \item $h$ is of class $C^{2k-1}$ if and only if, in Fermi coordinates of $\partial M_+$, $\partial_s^{2j-2}h_+\big|_{s=0}=0$ for every $j\in\{1,\dots,k\}$.
\end{enumerate}
In particular, $f$ is smooth if and only if all odd normal derivatives of $f_+$ vanish at $s=0$, and $h$ is smooth if and only if all even normal derivatives of $h_+$ vanish at $s=0$.
\end{proposicao}

This elementary observation is the mechanism behind Theorem \ref{thm:A}: in the next Section we show that the static equations force the normal derivatives of odd order of $g_{ab}$, and those of even order of $N$, to vanish on a horizon, so that $g$ and the odd extension of $N$ are smooth on the double.

\section{Black holes and the proof of Theorem \ref{thm:A}}\label{sec:horizons}

A static space $(M,g,N)$ is said to have a \emph{horizon boundary} if $\partial M=N^{-1}(0)$. This is the situation of static black holes: in the spacetime $-N^2dt^2+g$, the Killing field $\partial_t$ has norm $N$, and the slice $\{t=0\}$ meets the event horizon at the bifurcation surface of the Killing horizon, where $\partial_t$ vanishes \cite{CCH}. In Schwarzschild, for instance, $\partial M$ is the minimal sphere $\{r=2m\}$. We will see below that $N_s$ is a nonzero constant on each component of $\partial M$; this constant is the surface gravity of the corresponding component of the horizon, which is therefore non-degenerate.

By Proposition \ref{prop:paridade}, $g$ and $N$ are smooth on the double if and only if the odd normal derivatives of $g_{ab}$ and the even normal derivatives of $N$ vanish at $s=0$. This is proved by induction in Proposition \ref{prop:BH_smooth} below. We first establish the base case, together with the fact that $N_s\neq0$ on $\Sigma$, which the induction uses; the next step, giving $N\in C^5$ and $g\in C^4$, is computed directly in Appendix \ref{app:low}.

By definition, $N=0$ at $s=0$, so $N$ is of class $C^1$. In particular, the tangential derivatives $N_a$ and $N_{ab}$ also vanish at $s=0$. Evaluating \eqref{eq:1_GCC} at $s=0$ gives $N_{ss}=0$, so $N$ is of class $C^3$. Evaluating \eqref{eq:2_GCC} at $s=0$ gives $N_{sa}=0$; therefore $N_s$ is constant on each connected component of $\Sigma$. This constant is nonzero: otherwise, for each $y$ in that component, the function $s\mapsto N(y,s)$ would solve the linear equation $N_{ss}=\mathrm{Ric}_{ss}N$ given by \eqref{eq:1_GCC} with $N(y,0)=N_s(y,0)=0$, hence would vanish for small $s$; then $N$ would vanish on an open set, which is impossible since $\{N=0\}$ has empty interior (Section \ref{subsec:static}). Finally, evaluating \eqref{eq:3_GCC} at $s=0$ gives $g_{ab,s}N_s=0$, hence $g_{ab,s}=0$, and therefore $g$ is of class $C^2$.

\begin{proposicao}\label{prop:BH_smooth}
Let $(\bar M_+^n,g_+,N_+)$, $n\geq3$, be a static vacuum system with horizon boundary $\partial M_+=N_+^{-1}(0)$. Then, in Fermi coordinates along $\partial M_+$ and for every integer $k\geq0$, we have at $s=0$
\begin{equation}\label{eq:parity}
\partial_s^{2k}N_+=0\qquad\text{and}\qquad\partial_s^{2k+1}g_{ab}=0 .
\end{equation}
Consequently, if $(M,g,N)$ denotes the double of $(\bar M_+,g_+)$ via the orthogonal geodesics, with $N=N_+$ on the first copy and $N=-N_+$ on the second one, then $g$ and $N$ are of class $C^\infty$.
\end{proposicao}

\begin{demonstracao}
We omit the subscript $+$. Let us say that a function $u$, smooth on $U\times[0,T)$, is \emph{even to order $m$} if $\partial_s^ju=0$ at $s=0$ for every odd $j\leq m$, and \emph{odd to order $m$} if $\partial_s^ju=0$ at $s=0$ for every even $j\leq m$. Equivalently, the Taylor polynomial of degree $m$ of $u$ in the variable $s$ at $s=0$ contains only even, respectively only odd, powers of $s$. The following properties are straightforward consequences of the Leibniz rule:
\begin{itemize}
    \item tangential derivatives preserve both classes, since they commute with $\partial_s$;
    \item the product of two functions of the same parity to order $m$ is even to order $m$, and the product of two functions of opposite parities to order $m$ is odd to order $m$;
    \item $\partial_s$ maps functions that are even to order $m$ to functions that are odd to order $m-1$, and vice versa;
    \item if the $g_{ab}$ are even to order $m$, then so are $g^{ab}$ (differentiate $g_{ac}g^{cb}=\delta_a^b$), and hence so are $\bar\Gamma^c_{ab}$ and $\widebar{\mathrm{Ric}}_{ab}$, which are built from $g_{ab}$, $g^{ab}$ and their tangential derivatives.
\end{itemize}

We prove by induction on $k\geq1$ the statement
\[
(P_k):\qquad \partial_s^{2j}N=0\ \text{ for } 0\leq j\leq k,\qquad \partial_s^{2j-1}g_{ab}=0\ \text{ for } 1\leq j\leq k,\qquad\text{at } s=0.
\]
In other words, $N$ is odd to order $2k+1$ and $g_{ab}$ is even to order $2k$. The statement $(P_1)$, that is, $N=N_{ss}=0$ and $g_{ab,s}=0$ at $s=0$, was proved at the beginning of this section, where we also showed that $N_s$ is a nonzero constant on each component of $\Sigma$. Assume $(P_k)$.

\emph{Step 1: $\partial_s^{2k+1}g_{ab}=0$ at $s=0$.} Write \eqref{eq:Ric_3} as $\mathrm{Ric}_{ab}=-\frac12g_{ab,ss}+E_{ab}$, where
\[
E_{ab}=\widebar{\mathrm{Ric}}_{ab}-\frac{1}{4}g^{cd}g_{cd,s}g_{ab,s}+\frac{1}{2}g^{cd}g_{ac,s}g_{bd,s}.
\]
Since $g_{ab}$ is even to order $2k$ and $g_{ab,s}$ is odd to order $2k-1$, the function $E_{ab}$ is even to order $2k-1$. Therefore, for every odd $i\leq 2k-1$, we have at $s=0$
\[
\partial_s^{i}\mathrm{Ric}_{ab}=-\frac12\partial_s^{i+2}g_{ab},
\]
and this vanishes if $i\leq 2k-3$, by $(P_k)$. We now apply $\partial_s^{2k}$ to both sides of \eqref{eq:3_GCC},
\[
N\,\mathrm{Ric}_{ab}=N_{ab}+\frac12 g_{ab,s}N_s-\bar\Gamma^c_{ab}N_c,
\]
and evaluate at $s=0$. On the left-hand side, by the Leibniz rule,
\[
\partial_s^{2k}(N\,\mathrm{Ric}_{ab})=\sum_{j=0}^{2k}\binom{2k}{j}\,\partial_s^{j}N\,\partial_s^{2k-j}\mathrm{Ric}_{ab}.
\]
The terms with $j$ even vanish because $\partial_s^jN=0$. If $j$ is odd, then $2k-j$ is odd, and the corresponding term vanishes unless $2k-j=2k-1$. Hence
\[
\partial_s^{2k}(N\,\mathrm{Ric}_{ab})=2k\,N_s\Big(-\frac12\partial_s^{2k+1}g_{ab}\Big)=-k\,N_s\,\partial_s^{2k+1}g_{ab}.
\]
On the right-hand side, after applying $\partial_s^{2k}$, we have $\partial_s^{2k}N_{ab}=\partial_a\partial_b(\partial_s^{2k}N)=0$; the function $\bar\Gamma^c_{ab}N_c$ is odd to order $2k$, so $\partial_s^{2k}(\bar\Gamma^c_{ab}N_c)=0$; and
\[
\partial_s^{2k}\Big(\frac12g_{ab,s}N_s\Big)=\frac12\sum_{j=0}^{2k}\binom{2k}{j}\,\partial_s^{j+1}g_{ab}\,\partial_s^{2k-j+1}N=\frac12N_s\,\partial_s^{2k+1}g_{ab},
\]
because for $j$ even with $j\leq 2k-2$ we have $\partial_s^{j+1}g_{ab}=0$, and for $j$ odd the number $2k-j+1$ is even and at most $2k$, so $\partial_s^{2k-j+1}N=0$. Comparing both sides,
\[
-k\,N_s\,\partial_s^{2k+1}g_{ab}=\frac12N_s\,\partial_s^{2k+1}g_{ab},\qquad\text{that is,}\qquad \Big(k+\frac12\Big)N_s\,\partial_s^{2k+1}g_{ab}=0,
\]
and since $N_s\neq0$ we conclude that $\partial_s^{2k+1}g_{ab}=0$ at $s=0$.

\emph{Step 2: $\partial_s^{2k+2}N=0$ at $s=0$.} By Step 1, $g_{ab}$ is now even to order $2k+1$. Hence $g_{ab,ss}$ is even to order $2k-1$, $g^{ab}$ is even to order $2k+1$ and $g^{ab}_{,s}g_{ab,s}$ is even to order $2k$, so that, by \eqref{eq:Ric_1}, $\mathrm{Ric}_{ss}$ is even to order $2k-1$. We now apply $\partial_s^{2k}$ to both sides of \eqref{eq:1_GCC},
\[
N_{ss}=N\,\mathrm{Ric}_{ss},
\]
and evaluate at $s=0$. By the Leibniz rule,
\[
\partial_s^{2k+2}N=\sum_{j=0}^{2k}\binom{2k}{j}\,\partial_s^{j}N\,\partial_s^{2k-j}\mathrm{Ric}_{ss}=0,
\]
since $\partial_s^jN=0$ for $j$ even, while for $j$ odd the number $2k-j$ is odd and at most $2k-1$, so $\partial_s^{2k-j}\mathrm{Ric}_{ss}=0$.

Steps 1 and 2 give $(P_{k+1})$, which proves \eqref{eq:parity}. The last assertion follows from Proposition \ref{prop:paridade}, applied to $h_+=N_+$ and to $f_+=g_{ab}$.
\end{demonstracao}

\begin{observacao}[Horizon data determine the normal jets]\label{rem:jets}
The induction above can be organized so as to show more than parity. Write $h(s)=(g_{ab}(\cdot,s))$, $h_j=\partial_s^jh|_{s=0}$, $N_j=\partial_s^jN|_{s=0}$, and let $\kappa=N_s|_\Sigma$ be the surface gravity. Since $\mathrm{Ric}_{ab}=-\frac12h''+E$ by \eqref{eq:Ric_3}, where
\[
E=\widebar{\mathrm{Ric}}-\frac12Hh'+\frac12h'h^{-1}h',\qquad H=\frac12\operatorname{tr}_hh',
\]
the $ab$ and $ss$ components of \eqref{eq:1,2,3}, that is, \eqref{eq:3_GCC} and \eqref{eq:1_GCC}, can be written as
\begin{equation}\label{eq:jets_system}
(Nh')'=2NE-2D^2N,\qquad N''=N\,\mathrm{Ric}_{ss},
\end{equation}
where $D$ is the Levi-Civita connection of $h(s)$. We know that $N_0=0$, $N_1=\kappa$, $N_2=0$ and $h_1=0$. Assume that $h_0,\dots,h_m$ and $N_0,\dots,N_{m+1}$ are known for some $m\geq1$, and apply $\partial_s^m$ to both sides of the first equation in \eqref{eq:jets_system} at $s=0$. The left-hand side becomes
\[
\partial_s^{m+1}(Nh')=\sum_{j=0}^{m+1}\binom{m+1}{j}N_j\,h_{m+2-j},
\]
whose only unknown term is $(m+1)\kappa\,h_{m+1}$, since $N_0=0$. On the right-hand side, the factor $N$ in $NE$ vanishes at $s=0$, so only $h_0,\dots,h_m$ and $N_1,\dots,N_m$ appear. Since $\kappa\neq0$, $h_{m+1}$ is determined. Applying $\partial_s^m$ to the second equation in \eqref{eq:jets_system} then determines $N_{m+2}$, since $\mathrm{Ric}_{ss}$ contains at most two normal derivatives of $h$. Consequently, \emph{the pair $(h_0,\kappa)$ determines every normal jet of $h$ and $N$ at a horizon.} For $m=2k$, the coefficient $(m+1)\kappa=2(k+\frac12)\kappa$ is the one found in Step 1 of the proof above. The first coefficients are
\[
h_1=0,\quad h_2=\widebar{\mathrm{Ric}}(h_0),\quad h_3=0,\qquad N_2=0,\quad N_3=-\tfrac12\kappa\,\bar R(h_0),\quad N_4=0,
\]
that is,
\[
h(s)=h_0+\tfrac12s^2\,\widebar{\mathrm{Ric}}(h_0)+O(s^4),\qquad N(s)=\kappa s-\tfrac{1}{12}\kappa\,\bar R(h_0)\,s^3+O(s^5).
\]

In particular, two static vacuum systems $(\bar M_\pm,g_\pm,N_\pm)$ with horizon boundaries can be glued smoothly via the orthogonal geodesics along an isometry $\phi:\partial M_+\to\partial M_-$, as soon as their surface gravities agree, $\nu_+N_+=(\nu_-N_-)\circ\phi$, with $\nu_\pm$ the inward unit normals, and the lapse is taken to be $N_+$ on $M_+$ and $-N_-$ on $M_-$. Indeed, both sides have the same normal jets, by the above, and these have the parity of Proposition \ref{prop:BH_smooth}, so all derivatives match across $\Sigma$, as in Proposition \ref{prop:paridade}. The double is the special case of two copies of the same system.
\end{observacao}

\begin{corolario}\label{cor:BMuA}
Under the hypotheses of Proposition \ref{prop:BH_smooth}, the metric
\[
\gamma=\Big(\frac{1+N}{2}\Big)^{\frac{4}{n-2}}g
\]
on the double $M$, which equals $\big(\frac{1+N_+}{2}\big)^{\frac{4}{n-2}}g_+$ on one copy and $\big(\frac{1-N_+}{2}\big)^{\frac{4}{n-2}}g_+$ on the other, is of class $C^\infty$ in a neighbourhood of $\Sigma$.
\end{corolario}
\begin{demonstracao}
By Proposition \ref{prop:BH_smooth}, $g$ and $N$ are smooth on $M$, and $1+N>0$ near $\Sigma$, since $N=0$ there.
\end{demonstracao}

We conclude this section by collecting the results above in the proof of Theorem \ref{thm:A}.

\begin{proof}[Proof of Theorem \ref{thm:A}]
By Proposition \ref{prop:BH_smooth}, $g$ and $N$ are of class $C^\infty$ on $M$. On the first copy, $(g,N)$ satisfies \eqref{eq:1,2,3} and \eqref{eq:4} by hypothesis, and on the second one as well, since these equations are invariant under $N\mapsto-N$. As both sides of each equation are continuous on $M$, they also hold along $\Sigma$. Since $\partial M_+=N_+^{-1}(0)$ is the whole boundary, $M$ has no boundary, and $(M,g,N)$ is a smooth static vacuum system. 
\end{proof}

\section{Photon Spheres and the proof of Theorem \ref{thm:B}}\label{sec:photon}

Photon spheres are timelike hypersurfaces of a static spacetime along which null geodesics can remain trapped, such as the photon sphere of the Schwarzschild spacetime; their uniqueness in asymptotically flat static vacuum spacetimes was established in \cite{Ced, CG} for $n=3$ and in \cite{CCLdS} in every dimension $n\geq3$. In the Riemannian language of static systems they appear as follows.

Let $(M,g,N)$ be a static vacuum system with $N>0$, and let $\Sigma$ be a union of components of $\partial M$. We say that $\Sigma$ is a \emph{photon sphere} if
\begin{enumerate}
    \item $N$ is a positive constant on each connected component of $\Sigma$;
    \item $\Sigma$ is totally geodesic with respect to the optical (or Fermat) metric $\tilde g=N^{-2}g$.
\end{enumerate}
Strictly speaking, the photon sphere is the timelike hypersurface $\mathbb{R}\times\Sigma$ of the static spacetime $-N^2dt^2+g$, as explained below; as usual, we use the same name for its time-slice $\Sigma$.

Condition (2) can be expressed in terms of $g$. Let $\nu$ be a unit normal to $\Sigma$ with respect to $g$, so that $\tilde\nu=N\nu$ is a unit normal with respect to $\tilde g$, and let $X,Y$ be tangent to $\Sigma$. Writing $\tilde g=e^{2w}g$ with $w=-\log N$, the transformation law of the Levi-Civita connection under conformal changes \cite[Proposition 7.29]{LeeRiem} gives
\[
\tilde\nabla_X\tilde\nu=N\Big(\nabla_X\nu-\frac{\nu(N)}{N}\,X\Big),
\qquad\text{hence}\qquad
\widetilde{II}=\frac1N\Big(II-\frac{\nu(N)}{N}\,g\Big),
\]
where $II(X,Y)=g(\nabla_X\nu,Y)$ and $\widetilde{II}(X,Y)=\tilde g(\tilde\nabla_X\tilde\nu,Y)$. Thus (2) holds if and only if
\begin{equation}\label{eq:PS_umbilic}
II=\frac{\nu(N)}{N}\,g \quad\text{on } \Sigma.
\end{equation}

This definition agrees with the usual one \cite{Ced, CCLdS}, in which $\mathbb{R}\times\Sigma$ is a photon surface of the static spacetime $-N^2dt^2+g$, that is, a totally umbilic timelike hypersurface \cite[Theorem II.1]{CVE}, on which $N$ is constant: a direct computation shows that $\mathbb{R}\times\Sigma$ is totally umbilic if and only if \eqref{eq:PS_umbilic} holds. The properties of $\Sigma$ that we derive below by a local computation, namely umbilicity, constancy of $H$ and of $\nu(N)$, and a relation between $\bar R$ and $H$, also appear in \cite[Proposition 5.5]{CJVM} (see also \cite[Proposition 2.10]{CCLdS}).

We are interested in gluing two such systems along photon spheres. Let $(\bar M_\pm,g_\pm,N_\pm)$ be static vacuum systems with $N_\pm>0$, let $\Sigma_\pm\subset\partial M_\pm$ be photon spheres, and let $\phi:\Sigma_+\to\Sigma_-$ be an isometry with $N_-\circ\phi=N_+$ on $\Sigma_+$. Let $\nu$ be the unit normal to $\Sigma_+$ pointing into $M_+$, and $\mu$ the unit normal to $\Sigma_-$ pointing out of $M_-$, and assume that $\nu N_+\geq0$ and $\mu N_-\geq0$. We glue $\bar M_+$ and $\bar M_-$ along $\phi$ via the orthogonal geodesics, as in Section \ref{subsec:orthogonal}. In Fermi coordinates along $\Sigma$, where $\nu$ and $\mu$ both correspond to $\partial_s$ at $s=0$, this means that $N$ is continuous and $N_s\geq0$ on both sides. Since $II_{ab}=\frac12 g_{ab,s}$ in Fermi coordinates, \eqref{eq:PS_umbilic} gives, at $s=0$,
\begin{equation}\label{gabs=2Nsgab}
g_{ab,s}=2II_{ab}=2\,\frac{N_s}{N_0}\,g_{ab},
\end{equation}
where $N_0$ denotes the common value of $N_+$ and $N_-$ at $s=0$. This holds on both sides, so, for instance, the continuity of $N_s$ across $\Sigma$ yields $g\in C^1$.

\begin{proposicao}\label{prop:PS_C2}
Let $(\bar M_+^n,g_+,N_+)$ and $(\bar M_-^n,g_-,N_-)$ be static vacuum systems with $N_\pm>0$, and let $\Sigma_+\subset\partial M_+$ and $\Sigma_-\subset\partial M_-$ be photon spheres. Let $\phi:\Sigma_+\to\Sigma_-$ be an isometry with $N_-\circ\phi=N_+$ on $\Sigma_+$. Let $\nu$ be the unit normal to $\Sigma_+$ pointing into $M_+$ and $\mu$ the unit normal to $\Sigma_-$ pointing out of $M_-$, and assume that $\nu N_+\geq0$ and $\mu N_-\geq0$. Then, if $(M,g,N)$ denotes the gluing of the two systems along $\phi$ via the orthogonal geodesics, then $g$ is of class $C^2$ and $N$ is of class $C^3$.
\end{proposicao}
\begin{demonstracao}
We analyse the gluing in Fermi coordinates along $\Sigma$. Since regularity is a local question, we may assume that these coordinates are centred at a point of a single connected component of $\Sigma$. At $s=0$, $N=N_0>0$ is a constant common to both sides, and so is $g_{ab}$, because $\phi$ is an isometry; moreover, $N_s\geq0$ on both sides by hypothesis. Since $N$ is constant along $\Sigma$, its tangential derivatives $N_a$ and $N_{ab}$ vanish at $s=0$. By Section \ref{subsec:orthogonal}, in order to show that $N$ and $g$ are of class $C^2$ it suffices to show that $N_s$, $N_{ss}$, $g_{ab,s}$ and $g_{ab,ss}$ at $s=0$ can be written in terms of $g_{ab}$ and $N_0$ only.

We first prove that $N_s$ is constant along each component of $\Sigma$. In other words, we show that every photon sphere, besides being totally umbilic, has constant mean curvature on each connected component. Choose the coordinates $y^a$ on $\Sigma$ to be normal coordinates of $(\Sigma,g_{ab}|_{s=0})$ at a given point. By \eqref{eq:Ric_2} and \eqref{gabs=2Nsgab}, at $s=0$ and at the origin of these coordinates,
\begin{align*}
    \mathrm{Ric}_{sa}&=\frac{1}{2}g^{bc}\left[g_{ab,sc}-g_{bc,sa}\right]
    =g^{bc}\left[\left(\frac{g_{ab}N_s}{N_0}\right)_c-\left(\frac{g_{bc}N_s}{N_0}\right)_a\right]\\
    &=g^{bc}\,\frac{g_{ab}N_{sc}-g_{bc}N_{sa}}{N_0}
    =\frac{\delta^c_aN_{sc}-(n-1)N_{sa}}{N_0}
    =-\frac{(n-2)N_{sa}}{N_0}.
\end{align*}
On the other hand, since $N_b=0$ at $s=0$, equation \eqref{eq:2_GCC} gives $\mathrm{Ric}_{sa}=N_{sa}/N_0$ there. Combining both expressions, we find $(n-1)N_{sa}=0$, that is, $\partial_a(N_s)=0$ at the origin. Since the point was arbitrary, $N_s$ is constant along each component of $\Sigma$.

We now use \eqref{eq:4_GCC} to express $N_{ss}$ in terms of $N_s$ at $s=0$. Since $N_{ab}=N_c=0$ there, \eqref{eq:4_GCC} and \eqref{gabs=2Nsgab} give
\begin{equation}\label{NssNs2}
N_{ss}=-\frac{1}{2}g^{ab}g_{ab,s}N_s=-\frac{g^{ab}g_{ab}N_s^2}{N_0}=-(n-1)\frac{N_s^2}{N_0}.
\end{equation}
In particular, if $N_s$ coincides on both sides, so does $N_{ss}$. On the other hand, by \eqref{eq:1_GCC} and \eqref{eq:Ric_1}, at $s=0$,
\begin{align*}
    N_{ss}&=N_0\,\mathrm{Ric}_{ss}
    =N_0\left(-\frac{1}{2}g^{ab}g_{ab,ss}-\frac{1}{4}g^{ab}_{,s}g_{ab,s}\right)
    =N_0\left(-\frac{1}{2}g^{ab}g_{ab,ss}+\frac{1}{4}g^{ac}g^{bd}g_{cd,s}g_{ab,s}\right)\\
    &=N_0\left(-\frac{1}{2}g^{ab}g_{ab,ss}+\frac{N_s^2}{N_0^2}g^{ac}g^{bd}g_{cd}g_{ab}\right)
    =N_0\left(-\frac{1}{2}g^{ab}g_{ab,ss}+(n-1)\frac{N_s^2}{N_0^2}\right).
\end{align*}
Comparing with \eqref{NssNs2}, we obtain, at $s=0$,
\begin{equation}\label{eq:gabgabss}
g^{ab}g_{ab,ss}=4(n-1)\frac{N_s^2}{N_0^2}.
\end{equation}

Observe that, at $s=0$, $\widebar{\mathrm{Ric}}_{ab}$ and $\bar R$ coincide on both sides, since they depend only on $g_{ab}$ at $s=0$. Evaluating \eqref{eq:3_GCC} at $s=0$, where $N_{ab}=N_c=0$, we get
\[
N_0\,\mathrm{Ric}_{ab}=\frac{1}{2}g_{ab,s}N_s=\frac{N_s^2}{N_0}g_{ab},\qquad\text{that is,}\qquad \mathrm{Ric}_{ab}=\frac{N_s^2}{N_0^2}g_{ab}.
\]
On the other hand, by \eqref{eq:Ric_3} and \eqref{gabs=2Nsgab}, at $s=0$,
\begin{align}
    \mathrm{Ric}_{ab}&=\widebar{\mathrm{Ric}}_{ab}-\frac{1}{2}g_{ab,ss}-\frac{1}{4}g^{cd}g_{cd,s}g_{ab,s}+\frac{1}{2}g^{cd}g_{ac,s}g_{bd,s}\nonumber\\
    &=\widebar{\mathrm{Ric}}_{ab}-\frac{1}{2}g_{ab,ss}-\frac{N_s^2}{N_0^2}g^{cd}g_{cd}g_{ab}+2\frac{N_s^2}{N_0^2}g^{cd}g_{ac}g_{bd}\nonumber\\
    &=\widebar{\mathrm{Ric}}_{ab}-\frac{1}{2}g_{ab,ss}-(n-3)\frac{N_s^2}{N_0^2}g_{ab}.\label{Ricab_s=0}
\end{align}
Comparing both expressions for $\mathrm{Ric}_{ab}$, we conclude that, at $s=0$,
\begin{equation}\label{barRic=gabss+Ns2}
    \widebar{\mathrm{Ric}}_{ab}=\frac{1}{2}g_{ab,ss}+(n-2)\frac{N_s^2}{N_0^2}g_{ab}.
\end{equation}
Taking the trace and using \eqref{eq:gabgabss}, we obtain, at $s=0$,
\[
\bar R=\frac{1}{2}g^{ab}g_{ab,ss}+(n-2)(n-1)\frac{N_s^2}{N_0^2}
=2(n-1)\frac{N_s^2}{N_0^2}+(n-2)(n-1)\frac{N_s^2}{N_0^2}
=n(n-1)\frac{N_s^2}{N_0^2}.
\]
Since $N_s\geq0$ on both sides, we get $N_s=N_0\sqrt{\bar R/(n(n-1))}$ on each side, and the right-hand side depends only on $N_0$ and on the induced metric of $\Sigma$, which are common to both sides. Hence $N_s$ is continuous across $\Sigma$. This also gives a relation between the scalar curvature of the photon sphere and its mean curvature $H=g^{ab}II_{ab}=(n-1)N_s/N_0$, namely
\[
\bar{R}=\frac{n}{n-1}H^2.
\]
In particular, $\bar R$ is constant on each connected component of $\Sigma$. By \eqref{NssNs2}, $N_{ss}$ is also continuous, so $N$ is of class $C^2$. By \eqref{gabs=2Nsgab}, $g$ is of class $C^1$, and by \eqref{barRic=gabss+Ns2}, which expresses $g_{ab,ss}$ in terms of $\widebar{\mathrm{Ric}}_{ab}$, $N_s$ and $N_0$, $g$ is of class $C^2$.

It remains to prove that $N$ is of class $C^3$. By \eqref{eq:1_GCC}, \eqref{R=0_GCC} and \eqref{eq:3_GCC}, we have, not only at $s=0$,
\[
N_{ss}=N\,\mathrm{Ric}_{ss}=-N\,g^{ab}\mathrm{Ric}_{ab}=-g^{ab}\left(N_{ab}+\frac{1}{2}g_{ab,s}N_s-\bar\Gamma_{ab}^cN_c\right).
\]
We differentiate with respect to $s$ and evaluate at $s=0$. The terms containing $N_{ab}$, $N_{sab}=\partial_a\partial_b(N_s)$, $N_c$ or $N_{sc}=\partial_c(N_s)$ vanish there, because $N$ and $N_s$ are constant along $\Sigma$. Using \eqref{gabs=2Nsgab}, \eqref{NssNs2} and \eqref{eq:gabgabss}, we obtain
\begin{align*}
    N_{sss}&=-\frac{1}{2}g^{ab}_{,s}g_{ab,s}N_s-\frac{1}{2}g^{ab}g_{ab,ss}N_s-\frac{1}{2}g^{ab}g_{ab,s}N_{ss}\\
    &=2(n-1)\frac{N_s^3}{N_0^2}-2(n-1)\frac{N_s^3}{N_0^2}+(n-1)^2\frac{N_s^3}{N_0^2}
    =(n-1)^2\frac{N_s^3}{N_0^2}.
\end{align*}
Thus $N_{sss}$ coincides on both sides, and $N$ is of class $C^3$.
\end{demonstracao}

The first part of the proof above shows that the Cauchy data $(g_{ab},g_{ab,s},N,N_s)$ at $s=0$ coincide on both sides. The next proposition shows that, for static vacuum systems with $N\neq0$, this is all that is needed, in every dimension.

\begin{proposicao}\label{prop:Cauchy}
Let $(\bar M_+^n,g_+,N_+)$ and $(\bar M_-^n,g_-,N_-)$, $n\geq3$, be static vacuum systems, let $\Sigma_\pm\subset\partial M_\pm$ be open subsets of the boundaries on which $N_\pm\neq0$, and let $\phi:\Sigma_+\to\Sigma_-$ be an isometry. Let $\nu$ be the unit normal to $\Sigma_+$ pointing into $M_+$ and $\mu$ the unit normal to $\Sigma_-$ pointing out of $M_-$, and suppose that
\[
\phi^*II_-=II_+,\qquad N_-\circ\phi=N_+,\qquad (\mu N_-)\circ\phi=\nu N_+\qquad\text{on }\Sigma_+,
\]
where $II_+$ and $II_-$ are the second fundamental forms of $\Sigma_+$ and $\Sigma_-$ with respect to $\nu$ and $\mu$, respectively. Then the metric $g$ and the function $N$ obtained by gluing along $\phi$ via the orthogonal geodesics are of class $C^\infty$. In particular, $(M,g,N)$ is a static vacuum system in a neighbourhood of $\Sigma$.
\end{proposicao}

\begin{demonstracao}
In Fermi coordinates along $\Sigma$, the hypotheses say that $g_{ab}$, $g_{ab,s}=2II_{ab}$, $N$ and $N_s$, computed from either side, coincide at $s=0$. Wherever $N\neq0$, equations \eqref{eq:Ric_3} and \eqref{eq:3_GCC} give
\begin{equation}\label{eq:normal_g}
g_{ab,ss}=2\widebar{\mathrm{Ric}}_{ab}-\frac12g^{cd}g_{cd,s}g_{ab,s}+g^{cd}g_{ac,s}g_{bd,s}-\frac{2}{N}\Big(N_{ab}+\frac12g_{ab,s}N_s-\bar\Gamma^c_{ab}N_c\Big),
\end{equation}
and equation \eqref{eq:4_GCC} gives
\begin{equation}\label{eq:normal_N}
N_{ss}=-g^{ab}\Big(N_{ab}+\frac12g_{ab,s}N_s-\bar\Gamma^c_{ab}N_c\Big).
\end{equation}
The right-hand sides of \eqref{eq:normal_g} and \eqref{eq:normal_N} are given by the same universal expression on both sides of $\Sigma$, namely a smooth function of $g_{ab}$, $N$, their tangential derivatives of order at most two, and their first derivatives in $s$. Both equations hold up to $s=0$ on each side, since the systems are smooth up to the boundary. Differentiating them $k$ times with respect to $s$ and arguing by induction on $k$, we see that $\partial_s^{k+2}g_{ab}$ and $\partial_s^{k+2}N$ at $s=0$ are given by universal expressions in $\partial_s^jg_{ab}$ and $\partial_s^jN$ at $s=0$, $j\leq k+1$, and their tangential derivatives. Therefore all the normal derivatives of $g_{ab}$ and of $N$ at $s=0$ computed from the two sides coincide, and $g$ and $N$ are of class $C^\infty$ by Section \ref{subsec:orthogonal}. The static equations then hold on $\Sigma$ by continuity.
\end{demonstracao}

In particular, no regularity theorem for the static equations is needed: since the system is in normal form in $s$ where $N\neq0$, the matching of the Cauchy data already gives smoothness, in every dimension.

\begin{corolario}\label{cor:PS_smooth}
Under the hypotheses of Proposition \ref{prop:PS_C2}, in every dimension $n\geq3$, the metric $g$ and the function $N$ are of class $C^\infty$.
\end{corolario}
\begin{demonstracao}
By the proof of Proposition \ref{prop:PS_C2}, at $s=0$ and on both sides, $N=N_0$, $N_s=N_0\sqrt{\bar R/(n(n-1))}$ and $g_{ab,s}=2(N_s/N_0)g_{ab}$, where $\bar R$ is the scalar curvature of the common induced metric. Hence the hypotheses of Proposition \ref{prop:Cauchy} are satisfied.
\end{demonstracao}

\begin{observacao}[The Schwarzschild necks of \cite{CG}]\label{necks}
Let $n=3$ and let a component of the photon sphere have area $4\pi r_i^2$ and lapse $N_i>0$. The attached neck is the region $2m_i\leq r\leq r_i$ of the Schwarzschild system of mass $m_i=r_i/3$. With $v=(1-2m_i/r)^{1/2}$ one has $v(r_i)=1/\sqrt3$, so the normalized lapse of the neck is $\sqrt3\,N_i\,v$. For the normal $v\,\partial_r$ one gets $\nu N=N_i/(\sqrt3\,r_i)$, so $\lambda_{\rm neck}=1/(\sqrt3\,r_i)$. On the exterior side $\bar R=2/r_i^2=6\lambda^2$, so $|\lambda_{\rm ext}|=1/(\sqrt3\,r_i)$, and the normal pointing into the exterior has positive derivative of the lapse. The signed data agree, and Corollary \ref{cor:PS_smooth} applies. Moreover, since $dN\neq0$ near $\Sigma$, the field $X=\nabla N/|\nabla N|^2$ is smooth in the structure of the orthogonal geodesics, and flowing a chart of $\Sigma$ along $X$, with $N-N_i$ as the last coordinate, gives a smooth chart; this is the lapse collar used in \cite{CG}, so both differentiable structures coincide.
\end{observacao}

We conclude this section by collecting the results above in the proof of Theorem B.

\begin{proof}[Proof of Theorem \ref{thm:B}]
The hypotheses of Theorem \ref{thm:B} are those of Proposition \ref{prop:PS_C2}, so the result is Corollary \ref{cor:PS_smooth}.
\end{proof}

\section{Static systems with matter}\label{sec:matter}

The proof of Proposition \ref{prop:BH_smooth} uses very little of the vacuum equations, and it extends to several matter models. Consider a static spacetime $\hat g=-N^2dt^2+g$ on $\mathbb{R}\times M^n$, $n\geq3$, solving the Einstein equations with a matter source. We consider the following two systems, where $\varphi$ is a real scalar field with a smooth potential $V$ and $\psi$ is an electrostatic potential.

\emph{(S) Einstein--scalar field} (see, e.g., \cite{Reiris17, Anselli}). We normalize the scalar field so that the Einstein equations read $\mathrm{Ric}_{\hat g}=d\varphi\otimes d\varphi+V(\varphi)\,\hat g$. The static equations then become
\begin{equation}\label{eq:S}
N\,\mathrm{Ric}=\nabla^2N+N\big(d\varphi\otimes d\varphi+V(\varphi)\,g\big),\qquad \operatorname{div}(N\nabla\varphi)=\frac{n-1}{2}\,N\,V'(\varphi).
\end{equation}
This includes the vacuum equations with a cosmological constant, given by a constant field at a critical point of $V$.

\emph{(E) Electrostatic Einstein--Maxwell} (see, e.g., \cite[Definition 1]{ALL}, \cite[Definition 1]{FLRS} and \cite{CLS, BCC}). After multiplication by suitable powers of $N$, the equations read
\begin{equation}\label{eq:E}
N^2\,\mathrm{Ric}=N\,\nabla^2N+2\Big(\frac{1}{n-1}|d\psi|^2g-d\psi\otimes d\psi\Big),\qquad N\Delta\psi-\langle\nabla N,\nabla\psi\rangle=0,
\end{equation}
the second equation being $\operatorname{div}(N^{-1}\nabla\psi)=0$. In terms of the electric field $E$ of \cite{FLRS}, $d\psi=N E^\flat$, and \eqref{eq:E} is the system of \cite[Definition 1]{FLRS} with $\Lambda=0$. In neither case is the equation for $\Delta N$ needed.

\begin{teorema}\label{thm:matter}
Let $(\bar M_+^n,g_+,N_+,u_+)$, $n\geq3$, be a solution of (S), with $u_+=\varphi$, or of (E), with $u_+=\psi$, smooth up to the boundary, with $\partial M_+=N_+^{-1}(0)$. In case (E), assume that $dN_+\neq0$ at some point of each component of $\partial M_+$. Then, omitting the subscript $+$, the normal derivative $N_s$ is a nonzero constant along each component of $\partial M_+$; in case (E), moreover, $\psi$ is constant and $\psi_s=0$ along each component. In Fermi coordinates along $\partial M_+$ and for every $k\geq0$, we have at $s=0$
\[
\partial_s^{2k}N=0,\qquad \partial_s^{2k+1}g_{ab}=0,\qquad \partial_s^{2k+1}u=0 .
\]
Consequently, the double of $(\bar M_+,g_+)$, in which $g$ and $u$ are extended evenly and $N$ is extended as $-N_+$ to the second copy, is of class $C^\infty$ and solves the same system across $\Sigma$.
\end{teorema}

In case (S), $\nabla^2N=N\big(\mathrm{Ric}-d\varphi\otimes d\varphi-V(\varphi)g\big)$, and the non-vanishing of $N_s$ follows from a linear ODE argument along normal geodesics. In case (E), $N$ does not satisfy a linear homogeneous equation along geodesics, and we assume that $dN_+\neq0$ at some point of each component of the horizon, which then holds along the whole component; this is the case at non-degenerate horizons.

\begin{demonstracao}
\emph{Preliminaries.} In case (S), the $sa$ component of \eqref{eq:S} at $s=0$ gives $N_{sa}=0$, hence $N_s$ is constant on each component of $\Sigma$. This constant is nonzero: the $ss$ component of \eqref{eq:S} reads $N_{ss}=N\big(\mathrm{Ric}_{ss}-\varphi_s^2-V(\varphi)\big)$, so if $N_s$ vanished on a component, then along each normal geodesic starting at that component $N$ would solve a linear second order equation with zero initial data, and hence would vanish for small $s>0$, contradicting $N_+^{-1}(0)=\partial M_+$. In case (E), we evaluate the $ab$ and $ss$ components of \eqref{eq:E} at $s=0$, where the left-hand side and $N\nabla^2N$ vanish:
\[
\frac{1}{n-1}|d\psi|^2g_{ab}-\psi_a\psi_b=0,\qquad \frac{1}{n-1}|d\psi|^2-\psi_s^2=0 .
\]
Since $n-1\geq2$, there is a unit vector $v$ tangent to $\Sigma$ and orthogonal to $\nabla^\Sigma\psi$; applying the first identity to $(v,v)$ gives $|d\psi|^2=0$, so $\psi_s=0$ and $\psi$ is locally constant on $\Sigma$. Differentiating the $sa$ component of \eqref{eq:E} once in $s$ and evaluating at $s=0$, every term vanishes except $N_sN_{sa}$, hence $N_{sa}=0$ wherever $N_s\neq0$. Thus, on each component, the set where $N_s$ equals a given nonzero value is open and closed, and the hypothesis implies that $N_s$ is a nonzero constant.

\emph{Induction.} Let $(P_k)$ be the statement that $\partial_s^{2j}N=0$ for $0\leq j\leq k$ and $\partial_s^{2j-1}g_{ab}=\partial_s^{2j-1}u=0$ for $1\leq j\leq k$, at $s=0$. The statement $(P_0)$ is $N=0$ on $\Sigma$. Assume $(P_k)$ for some $k\geq0$. We use the parity calculus of the proof of Proposition \ref{prop:BH_smooth}, together with two facts: in Fermi coordinates the Laplacian is $\Delta u=u_{ss}+Hu_s+\bar\Delta u$, where $H=\frac12g^{ab}g_{ab,s}$ and $\bar\Delta$ is the Laplacian of the leaves $\{s=\text{const}\}$; and a tangential derivative of a function vanishing on $\Sigma$ vanishes on $\Sigma$.

\emph{Step 1: the field.} In case (S), we write the field equation as
\[
N\Delta\varphi+N_s\varphi_s+g^{ab}N_a\varphi_b=\frac{n-1}{2}\,N\,V'(\varphi)
\]
and apply $\partial_s^{2k}$ at $s=0$. All terms vanish by parity, except $2k\,N_s\,\partial_s^{2k+1}\varphi$, coming from $N\varphi_{ss}$, and $N_s\,\partial_s^{2k+1}\varphi$, coming from $N_s\varphi_s$. Hence
\[
(2k+1)\,N_s\,\partial_s^{2k+1}\varphi=0 .
\]
In case (E), the same computation for $N\Delta\psi-N_s\psi_s-g^{ab}N_a\psi_b=0$ gives $(2k-1)\,N_s\,\partial_s^{2k+1}\psi=0$. In both cases $\partial_s^{2k+1}u=0$.

\emph{Step 2: the metric.} In case (S), the matter term in the $ab$ component of \eqref{eq:S} is $NS_{ab}$, where $S_{ab}=\varphi_a\varphi_b+V(\varphi)g_{ab}$ is even to order $2k$. Hence $\partial_s^{2k}(NS_{ab})=0$, and the computation of Step 1 in the proof of Proposition \ref{prop:BH_smooth} gives $(k+\frac12)N_s\,\partial_s^{2k+1}g_{ab}=0$. In case (E), we apply $\partial_s^{2k+1}$ to the $ab$ component of \eqref{eq:E}. Using that $N^2$ is even to order $2k+1$ with $\partial_s^2(N^2)=2N_s^2$ at $s=0$, that $(\nabla^2N)_{ab}$ is odd to order $2k-1$ with $\partial_s^{2k}(\nabla^2N)_{ab}=\frac12N_s\,\partial_s^{2k+1}g_{ab}$, and that the terms in $\psi$ are even to order $2k+1$ by Step 1, we get
\[
-(2k+1)\Big(k+\frac12\Big)N_s^2\,\partial_s^{2k+1}g_{ab}=0 .
\]

\emph{Step 3: the lapse.} In case (S), we apply $\partial_s^{2k}$ to $N_{ss}=N(\mathrm{Ric}_{ss}-S_{ss})$, where $S_{ss}=\varphi_s^2+V(\varphi)$; the right-hand side is the product of $N$ with a function even to order $2k$, so $\partial_s^{2k+2}N=0$. In case (E), we apply $\partial_s^{2k+1}$ to the $ss$ component
\[
N^2\mathrm{Ric}_{ss}=NN_{ss}+2\Big(\frac{1}{n-1}g^{ab}\psi_a\psi_b-\frac{n-2}{n-1}\psi_s^2\Big);
\]
by Steps 1 and 2, only the term $(2k+1)N_s\,\partial_s^{2k+2}N$ survives, so $\partial_s^{2k+2}N=0$.

Steps 1--3 give $(P_{k+1})$. The last assertion follows from Proposition \ref{prop:paridade} and from the invariance of \eqref{eq:S} and \eqref{eq:E} under $N\mapsto-N$.
\end{demonstracao}

\begin{observacao}[Photon spheres with matter]
Where $N>0$, the systems \eqref{eq:S} and \eqref{eq:E}, written in Fermi coordinates, are in normal form in $s$ for $(g_{ab},N,u)$, and the proof of Proposition \ref{prop:Cauchy} applies verbatim: if the Cauchy data $(g_{ab},g_{ab,s},N,N_s,u,u_s)$ coincide on both sides of $\Sigma$, the gluing is of class $C^\infty$. Whether the photon sphere conditions determine $u$ and $u_s$ along $\Sigma$ depends on the model; for the electrostatic case see \cite{CGelectro, CJVM}.
\end{observacao}

\appendix

\section{Proofs of the formulas in Fermi coordinates}\label{app:collar}

\begin{demonstracao}[Proof of Proposition \ref{prop:Christoffel}]
Since $g_{ss}=1$ and $g_{sa}=0$, we have $g_{si,j}=0$. We compute $\Gamma_{ij}^k=\frac{1}{2}g^{kl}(g_{li,j}+g_{lj,i}-g_{ij,l})$. First,
\[
\Gamma^s_{ij}=\frac{1}{2}g^{sl}(g_{li,j}+g_{lj,i}-g_{ij,l})=\frac{1}{2}g^{ss}(g_{si,j}+g_{sj,i}-g_{ij,s})=-\frac{1}{2}g_{ij,s}.
\]
In particular,
\[
\Gamma_{sj}^s=0\qquad\text{and}\qquad\Gamma_{ab}^s=-\frac{1}{2}g_{ab,s}.
\]
Next,
\[
\Gamma^a_{ij}=\frac{1}{2}g^{al}(g_{li,j}+g_{lj,i}-g_{ij,l})=\frac{1}{2}g^{ab}(g_{bi,j}+g_{bj,i}-g_{ij,b}),
\]
which implies that
\[
\Gamma^a_{sj}=\frac{1}{2}g^{ab}(g_{bs,j}+g_{bj,s}-g_{sj,b})=\frac{1}{2}g^{ab}g_{bj,s}.
\]
Therefore
\[
\Gamma^a_{ss}=0\qquad\text{and}\qquad\Gamma^a_{sc}=\frac{1}{2}g^{ab}g_{bc,s}.
\]
Finally,
\[
\Gamma^{a}_{bc}=\frac{1}{2}g^{al}(g_{lb,c}+g_{lc,b}-g_{bc,l})=\frac{1}{2}g^{ad}(g_{db,c}+g_{dc,b}-g_{bc,d}),
\]
that is, $\Gamma^a_{bc}=\bar{\Gamma}^a_{bc}$ for every $s$.
\end{demonstracao}

\begin{demonstracao}[Proof of Proposition \ref{prop:Ricci}]
We use $\mathrm{Ric}_{ij}=\Gamma^k_{ij,k}-\Gamma^k_{ki,j}+\Gamma^k_{kl}\Gamma^l_{ij}-\Gamma^k_{il}\Gamma^l_{kj}$ and the expressions \eqref{GammasGCC} for the Christoffel symbols.

For \eqref{eq:Ric_1}, we have
\begin{align*}
    \mathrm{Ric}_{ss}&=\Gamma^k_{ss,k}-\Gamma^k_{ks,s}+\Gamma^k_{kl}\Gamma^l_{ss}-\Gamma^k_{sl}\Gamma^l_{ks}\\
    &=-\Gamma^a_{as,s}-\Gamma^a_{sb}\Gamma^b_{as}\\
    &=-\left(\frac{1}{2}g^{ab}g_{ab,s}\right)_s-\frac{1}{4}g^{ac}g_{bc,s}g^{bd}g_{ad,s}\\
    &=-\frac{1}{2}g^{ab}g_{ab,ss}-\frac{1}{2}g^{ab}_{,s}g_{ab,s}+\frac{1}{4}g^{ad}_{,s}g_{ad,s}\\
    &=-\frac{1}{2}g^{ab}g_{ab,ss}-\frac{1}{4}g^{ab}_{,s}g_{ab,s}.
\end{align*}
Here we used that $g^{ab}_{,s}=-g^{ac}g^{bd}g_{cd,s}$.

For \eqref{eq:Ric_2}, we have
\begin{align*}
    \mathrm{Ric}_{sa}&=\Gamma^k_{as,k}-\Gamma^k_{ka,s}+\Gamma^k_{kl}\Gamma^l_{as}-\Gamma^k_{al}\Gamma^l_{ks}\\
    &=\Gamma^b_{as,b}-\Gamma^b_{ba,s}+\Gamma^b_{bc}\Gamma^c_{as}-\Gamma^b_{ac}\Gamma^c_{bs}\\
    &=\left(\frac{1}{2}g^{bc}g_{ca,s}\right)_b-\bar\Gamma^b_{ba,s}+\frac{1}{2}\bar\Gamma^b_{bc}g^{cd}g_{ad,s}-\frac{1}{2}\bar\Gamma^b_{ac}g^{cd}g_{bd,s}\\
    &=\frac{1}{2}g^{bc}_{,b}g_{ca,s}+\frac{1}{2}g^{bc}g_{ca,sb}-\left(\frac{1}{2}g^{bc}(g_{bc,a}+g_{ac,b}-g_{ab,c})\right)_s\\
    &\quad+\frac{1}{4}g^{be}(g_{be,c}+g_{ce,b}-g_{bc,e})g^{cd}g_{ad,s}-\frac{1}{2}\bar\Gamma^b_{ac}g^{cd}g_{bd,s}\\
    &=-\frac{1}{2}g^{bd}g^{ce}g_{de,b}g_{ca,s}+\frac{1}{2}g^{bc}g_{ca,sb}+\frac{1}{2}g^{db}g^{ec}g_{de,s}(g_{bc,a}+g_{ac,b}-g_{ab,c})\\
    &\quad-\frac{1}{2}g^{bc}(g_{bc,as}+g_{ac,bs}-g_{ab,cs})+\frac{1}{4}g^{be}(g_{be,c}+g_{ce,b}-g_{bc,e})g^{cd}g_{ad,s}-\frac{1}{2}\bar\Gamma^b_{ac}g^{cd}g_{bd,s}.
\end{align*}
The terms in the last expression split into three groups,
\begin{align*}
(A)&=\frac12g^{bc}g_{ca,sb}-\frac12g^{bc}\big(g_{bc,as}+g_{ac,bs}-g_{ab,cs}\big),\\
(B)&=\frac12g^{db}g^{ec}g_{de,s}\big(g_{bc,a}+g_{ac,b}-g_{ab,c}\big)-\frac12\bar\Gamma^b_{ac}g^{cd}g_{bd,s},\\
(C)&=-\frac12g^{bd}g^{ce}g_{de,b}g_{ca,s}+\frac14g^{be}\big(g_{be,c}+g_{ce,b}-g_{bc,e}\big)g^{cd}g_{ad,s},
\end{align*}
and we show that
\[
(A)=\frac12g^{bc}\big(g_{ab,cs}-g_{bc,as}\big),\qquad
(B)=\frac12\bar\Gamma^b_{ac}g^{cd}g_{bd,s},\qquad
(C)=-\frac12\bar\Gamma^d_{bc}g^{bc}g_{ad,s},
\]
which gives \eqref{eq:Ric_2}. The identity for $(A)$ is immediate, since $g_{ca,sb}=g_{ac,bs}$.

For $(C)$, swapping the summation indices $c$ and $d$ in the first term, we get
\[
-\frac{1}{2}g^{bd}g^{ce}g_{de,b}g_{ca,s}=-\frac{1}{2}g^{bc}g^{de}g_{ce,b}g_{da,s},
\]
and swapping $c$ and $e$ in the second term, we get
\[
\frac{1}{4}g^{be}(g_{be,c}+g_{ce,b}-g_{bc,e})g^{cd}g_{ad,s}
=\frac{1}{4}g^{bc}(g_{bc,e}+g_{ec,b}-g_{be,c})g^{ed}g_{ad,s}.
\]
Summing these two terms, we obtain
\begin{align*}
    (C)&=\frac{1}{4}g^{bc}g_{ad,s}g^{de}(g_{bc,e}+g_{ec,b}-g_{be,c}-2g_{ce,b})\\
    &=\frac{1}{4}g^{bc}g_{ad,s}g^{de}(g_{bc,e}-g_{ec,b}-g_{be,c})\\
    &=-\frac{1}{2}g^{bc}g_{ad,s}\bar\Gamma^d_{bc},
\end{align*}
as claimed.

For $(B)$, it suffices to notice that
\begin{align*}
    \frac{1}{2}g^{db}g^{ec}g_{de,s}(g_{bc,a}+g_{ac,b}-g_{ab,c})
    &=\frac{1}{2}g^{de}g^{bc}g_{db,s}(g_{ec,a}+g_{ac,e}-g_{ae,c})\\
    &=\frac{1}{2}g^{dc}g^{be}g_{db,s}(g_{ce,a}+g_{ae,c}-g_{ac,e})\\
    &=\bar\Gamma^b_{ac}g^{dc}g_{bd,s},
\end{align*}
where in the first equality we swap the summation indices $b$ and $e$, and in the second one we swap $e$ and $c$. Hence $(B)=\bar\Gamma^b_{ac}g^{cd}g_{bd,s}-\frac12\bar\Gamma^b_{ac}g^{cd}g_{bd,s}=\frac12\bar\Gamma^b_{ac}g^{cd}g_{bd,s}$.

For \eqref{eq:Ric_3}, we have
\begin{align*}
    \mathrm{Ric}_{ab}&=\Gamma^k_{ab,k}-\Gamma^k_{ka,b}+\Gamma^k_{kl}\Gamma^l_{ab}-\Gamma^k_{al}\Gamma^l_{kb}\\
    &=\Gamma^c_{ab,c}-\Gamma^c_{ca,b}+\Gamma^c_{cd}\Gamma^d_{ab}-\Gamma^c_{ad}\Gamma^d_{cb}
    +\Gamma^s_{ab,s}+\Gamma^c_{cs}\Gamma^s_{ab}-\Gamma^c_{as}\Gamma^s_{cb}-\Gamma^s_{ad}\Gamma^d_{sb}\\
    &=\bar\Gamma^c_{ab,c}-\bar\Gamma^c_{ca,b}+\bar\Gamma^c_{cd}\bar\Gamma^d_{ab}-\bar\Gamma^c_{ad}\bar\Gamma^d_{cb}\\
    &\quad-\frac{1}{2}g_{ab,ss}-\frac{1}{4}g^{cd}g_{cd,s}g_{ab,s}+\frac{1}{4}g^{cd}g_{ad,s}g_{cb,s}+\frac{1}{4}g^{dc}g_{bc,s}g_{ad,s}\\
    &=\widebar{\mathrm{Ric}}_{ab}-\frac{1}{2}g_{ab,ss}+\frac{1}{2}g^{cd}g_{ad,s}g_{bc,s}-\frac{1}{4}g^{cd}g_{cd,s}g_{ab,s}.
\end{align*}
\end{demonstracao}

\section{Explicit computations of low order}\label{app:low}

In this appendix we keep the direct computations of the first normal derivatives, which give explicit formulas and illustrate the general arguments of Sections \ref{sec:horizons} and \ref{sec:photon}.

\subsection{Horizons}

Since the double is constructed via the orthogonal geodesics, we analyse $g$ and $N$ in Fermi coordinates along $\Sigma=\partial M_+$. By Proposition \ref{prop:paridade}, $N$ is of class $C^1$ if $N=0$ on $\Sigma$, and so on: we will show that $N=N_{ss}=N_{ssss}=0$ at $s=0$, so that $N$ is of class $C^5$. As for $g$, only the components $g_{ab}$ need to be analysed, since $g_{ss}=1$ and $g_{as}=0$ are smooth. We will show that $g_{ab,s}=0$ at $s=0$, so that $g$ is of class $C^2$, and, if $n=3$, that also $g_{ab,sss}=0$ at $s=0$, so that $g$ is of class $C^4$.

\begin{proposicao}\label{prop:BH_C5}
Let $(\bar M_+,g_+,N_+)$ be a static vacuum system with horizon boundary $\partial M_+=N_+^{-1}(0)$, and let $(M,g,N)$ be its double via the orthogonal geodesics. Then $g$ is of class $C^2$ and $N$ is of class $C^5$.
\end{proposicao}

\begin{demonstracao}
It suffices to show that $N_{ssss}=0$ at $s=0$. Differentiating \eqref{eq:2_GCC} with respect to $s$ and evaluating at $s=0$, we get
\[
\mathrm{Ric}_{sa}=0\quad\text{at } s=0.
\]
This also follows directly from \eqref{eq:Ric_2}, since every term there contains $g_{ab,s}$ or a tangential derivative of it, and $g_{ab,s}=0$ along $\Sigma$. Hence, at $s=0$,
\[
\mathrm{Ric}_{sa,b}=0.
\]
Therefore, evaluating \eqref{dvRcs_GCC} at $s=0$, we obtain
\begin{equation}\label{Ricsss=0}
\mathrm{Ric}_{ss,s}=0.
\end{equation}
Differentiating \eqref{eq:1_GCC} twice with respect to $s$ and evaluating at $s=0$, we conclude that
\[
N_{ssss}=2N_s\,\mathrm{Ric}_{ss,s}=0.
\]
\end{demonstracao}

\begin{proposicao}\label{prop:BH_C4}
Let $(\bar M_+,g_+,N_+)$ be a static vacuum system with horizon boundary $\partial M_+=N_+^{-1}(0)$, and let $(M,g,N)$ be its double via the orthogonal geodesics. If $n=3$, then $g$ is of class $C^4$.
\end{proposicao}

\begin{demonstracao}
It suffices to show that $g_{ab,sss}=0$ at $s=0$. Since the leaves $\{s=\text{const}\}$ are two-dimensional, we have
\[
\widebar{\mathrm{Ric}}_{ab}=\frac{1}{n-1}\bar R\,g_{ab},
\]
which implies that, at $s=0$, where $g_{ab,s}=0$,
\[
\widebar{\mathrm{Ric}}_{ab,s}=\frac{1}{n-1}\bar R_s\,g_{ab}.
\]
Differentiating \eqref{eq:Ric_3} with respect to $s$ and evaluating at $s=0$, we get
\[
\mathrm{Ric}_{ab,s}=\widebar{\mathrm{Ric}}_{ab,s}-\frac{1}{2}g_{ab,sss}.
\]
Differentiating \eqref{eq:3_GCC} twice with respect to $s$ and evaluating at $s=0$, we get
\[
2\,\mathrm{Ric}_{ab,s}=\frac{1}{2}g_{ab,sss}.
\]
These two equations imply that, at $s=0$,
\[
\widebar{\mathrm{Ric}}_{ab,s}=\frac{3}{4}g_{ab,sss}=3\,\mathrm{Ric}_{ab,s}.
\]
Differentiating \eqref{R=0_GCC} with respect to $s$, evaluating at $s=0$ and using \eqref{Ricsss=0}, we get
\[
g^{ab}\mathrm{Ric}_{ab,s}=-\mathrm{Ric}_{ss,s}=0.
\]
Therefore, at $s=0$,
\[
0=3g^{ab}\mathrm{Ric}_{ab,s}=g^{ab}\widebar{\mathrm{Ric}}_{ab,s}=\bar R_s,
\]
and we conclude that
\[
g_{ab,sss}=\frac{4}{3}\widebar{\mathrm{Ric}}_{ab,s}=\frac{4}{3(n-1)}\bar R_s\,g_{ab}=0.
\]
\end{demonstracao}

\begin{observacao}\label{rem:BH_alln}
The hypothesis $n=3$ in Proposition \ref{prop:BH_C4} is used only to write $\widebar{\mathrm{Ric}}_{ab}=\frac{1}{n-1}\bar R\,g_{ab}$, which holds because the leaves are two-dimensional, and it can be avoided. Indeed, $\widebar{\mathrm{Ric}}_{ab}$ depends only on $g_{ab}(\cdot,s)$ and its tangential derivatives, so that $\widebar{\mathrm{Ric}}_{ab,s}$ is a linear expression in $g_{ab,s}$ and its tangential derivatives of order at most two. Since $g_{ab,s}=0$ along $\Sigma$, we get $\widebar{\mathrm{Ric}}_{ab,s}=0$ at $s=0$ in every dimension. As the identity $\widebar{\mathrm{Ric}}_{ab,s}=\frac{3}{4}g_{ab,sss}$ obtained in the proof above does not use $n=3$, it gives $g_{ab,sss}=0$. Hence $g$ is of class $C^4$ and $N$ is of class $C^5$ for every $n\geq3$. This is the case $k=1$ of Step 1 in the proof of Proposition \ref{prop:BH_smooth}.
\end{observacao}

\subsection{Photon spheres in dimension three}

Under the hypotheses of Proposition \ref{prop:PS_C2}, smoothness of the gluing follows from Corollary \ref{cor:PS_smooth}. Here we compute explicitly the third normal derivative of the metric when $n=3$. In this case the leaves $\{s=\text{const}\}$ are surfaces, so that $\widebar{\mathrm{Ric}}_{ab}=\frac{\bar R}{n-1}g_{ab}$; this is the only place where $n=3$ is used, and we keep the letter $n$ in the formulas to ease the comparison with Remark \ref{rem:PS_alln} below, which gives the corresponding formula in every dimension.

\begin{proposicao}\label{prop:PS_n3}
Under the hypotheses of Proposition \ref{prop:PS_C2}, if $n=3$, then, at $s=0$,
\[
g_{ab,sss}=2\,\frac{N_s^3}{N_0^3}\,g_{ab}.
\]
\end{proposicao}

\begin{demonstracao}
Our goal is to write $g_{ab,sss}$ at $s=0$ in terms of $N_s$, $N_0$ and $g_{ab}$. Since $n=3$, we have $\widebar{\mathrm{Ric}}_{ab}=\frac{1}{n-1}\bar R\,g_{ab}$ on each leaf, and therefore
\[
\widebar{\mathrm{Ric}}_{ab,s}=\frac{1}{n-1}\bar R_s\,g_{ab}+\frac{1}{n-1}\bar R\,g_{ab,s}.
\]
Thus, at $s=0$, by the expressions for $\bar R$ and $g_{ab,s}$ obtained in the proof of Proposition \ref{prop:PS_C2},
\[
\widebar{\mathrm{Ric}}_{ab,s}=g_{ab}\left(\frac{\bar R_s}{n-1}+2n\frac{N_s^3}{N_0^3}\right).
\]
Moreover, \eqref{barRic=gabss+Ns2} gives, at $s=0$,
\begin{align*}
    g_{ab,ss}&=2\widebar{\mathrm{Ric}}_{ab}-2(n-2)\frac{N_s^2}{N_0^2}g_{ab}
    =2g_{ab}\left(\frac{\bar R}{n-1}-(n-2)\frac{N_s^2}{N_0^2}\right)\\
    &=2g_{ab}\left(\frac{n(n-1)N_s^2}{(n-1)N_0^2}-(n-2)\frac{N_s^2}{N_0^2}\right)
    =4\frac{N_s^2}{N_0^2}g_{ab}.
\end{align*}

We now differentiate \eqref{eq:Ric_3} with respect to $s$ and evaluate at $s=0$. Since this expression is lengthy, we proceed term by term. We have
\[
\mathrm{Ric}_{ab,s}=\widebar{\mathrm{Ric}}_{ab,s}-\frac{1}{2}g_{ab,sss}-\left(\frac{1}{4}g^{cd}g_{cd,s}g_{ab,s}\right)_s+\left(\frac{1}{2}g^{cd}g_{ac,s}g_{bd,s}\right)_s.
\]
By \eqref{gabs=2Nsgab} and \eqref{eq:gabgabss}, at $s=0$,
\begin{align*}
    \left(\frac{1}{4}g^{cd}g_{cd,s}g_{ab,s}\right)_s
    &=\frac{1}{4}\left(g^{cd}_{,s}g_{cd,s}g_{ab,s}+g^{cd}g_{cd,ss}g_{ab,s}+g^{cd}g_{cd,s}g_{ab,ss}\right)\\
    &=\frac{1}{4}\left(-g^{ce}g^{df}g_{ef,s}g_{cd,s}g_{ab,s}+g^{cd}g_{cd,ss}g_{ab,s}+g^{cd}g_{cd,s}g_{ab,ss}\right)\\
    &=\frac{1}{4}\left(-8(n-1)\frac{N_s^3}{N_0^3}+8(n-1)\frac{N_s^3}{N_0^3}+8(n-1)\frac{N_s^3}{N_0^3}\right)g_{ab}\\
    &=2(n-1)\frac{N_s^3}{N_0^3}g_{ab}
\end{align*}
and
\begin{align*}
    \left(\frac{1}{2}g^{cd}g_{ac,s}g_{bd,s}\right)_s
    &=\frac{1}{2}\left(g^{cd}_{,s}g_{ac,s}g_{bd,s}+g^{cd}g_{ac,ss}g_{bd,s}+g^{cd}g_{ac,s}g_{bd,ss}\right)\\
    &=\frac{1}{2}\left(-g^{ce}g^{df}g_{ef,s}g_{ac,s}g_{bd,s}+g^{cd}g_{ac,ss}g_{bd,s}+g^{cd}g_{ac,s}g_{bd,ss}\right)\\
    &=\frac{1}{2}\left(-8\frac{N_s^3}{N_0^3}+8\frac{N_s^3}{N_0^3}+8\frac{N_s^3}{N_0^3}\right)g_{ab}
    =4\frac{N_s^3}{N_0^3}g_{ab}.
\end{align*}
Collecting the terms, we obtain, at $s=0$,
\begin{align}
    \mathrm{Ric}_{ab,s}
    &=\widebar{\mathrm{Ric}}_{ab,s}-\frac{1}{2}g_{ab,sss}-2(n-1)\frac{N_s^3}{N_0^3}g_{ab}+4\frac{N_s^3}{N_0^3}g_{ab}\nonumber\\
    &=g_{ab}\left(\frac{\bar R_s}{n-1}+2n\frac{N_s^3}{N_0^3}\right)-\frac{1}{2}g_{ab,sss}-2(n-3)\frac{N_s^3}{N_0^3}g_{ab}\nonumber\\
    &=g_{ab}\left(\frac{\bar R_s}{n-1}+6\frac{N_s^3}{N_0^3}\right)-\frac{1}{2}g_{ab,sss}.\label{Ricabs_1}
\end{align}
Taking the trace, at $s=0$,
\begin{equation}\label{barRs_gabgabsss}
    g^{ab}\mathrm{Ric}_{ab,s}=\bar R_s+6(n-1)\frac{N_s^3}{N_0^3}-\frac{1}{2}g^{ab}g_{ab,sss}.
\end{equation}

Differentiating \eqref{R=0_GCC} with respect to $s$, we obtain
\begin{equation}\label{R=0,s_coord}
    g^{ab}\mathrm{Ric}_{ab,s}=-g^{ab}_{,s}\mathrm{Ric}_{ab}-\mathrm{Ric}_{ss,s}.
\end{equation}
By \eqref{Ricab_s=0}, at $s=0$,
\begin{align*}
    \mathrm{Ric}_{ab}
    &=\widebar{\mathrm{Ric}}_{ab}-\frac{1}{2}g_{ab,ss}-(n-3)\frac{N_s^2}{N_0^2}g_{ab}
    =\frac{\bar R}{n-1}g_{ab}-2\frac{N_s^2}{N_0^2}g_{ab}-(n-3)\frac{N_s^2}{N_0^2}g_{ab}\\
    &=\big(n-2-(n-3)\big)\frac{N_s^2}{N_0^2}g_{ab}
    =\frac{N_s^2}{N_0^2}g_{ab},
\end{align*}
hence
\[
g^{ab}_{,s}\mathrm{Ric}_{ab}=-g^{ac}g^{bd}g_{cd,s}g_{ab}\frac{N_s^2}{N_0^2}=-2(n-1)\frac{N_s^3}{N_0^3}.
\]
On the other hand, by \eqref{eq:1_GCC} and \eqref{NssNs2}, at $s=0$,
\[
\mathrm{Ric}_{ss}=\frac{N_{ss}}{N_0}=-(n-1)\frac{N_s^2}{N_0^2}.
\]
Differentiating \eqref{eq:1_GCC} with respect to $s$, we get $N_s\mathrm{Ric}_{ss}+N\mathrm{Ric}_{ss,s}=N_{sss}$, so that, by the value of $N_{sss}$ found in the proof of Proposition \ref{prop:PS_C2}, at $s=0$,
\[
\mathrm{Ric}_{ss,s}=\frac{N_{sss}}{N_0}-\frac{N_s}{N_0}\mathrm{Ric}_{ss}=(n-1)^2\frac{N_s^3}{N_0^3}+(n-1)\frac{N_s^3}{N_0^3}=n(n-1)\frac{N_s^3}{N_0^3}.
\]
Substituting into \eqref{R=0,s_coord}, we obtain, at $s=0$,
\[
g^{ab}\mathrm{Ric}_{ab,s}=-(n-1)(n-2)\frac{N_s^3}{N_0^3}.
\]

We now differentiate \eqref{eq:Ric_1} with respect to $s$:
\[
\mathrm{Ric}_{ss,s}=-\frac{3}{4}g^{ab}_{,s}g_{ab,ss}-\frac{1}{2}g^{ab}g_{ab,sss}-\frac{1}{4}g^{ab}_{,ss}g_{ab,s}.
\]
The left-hand side at $s=0$ is already known, and we compute the first and last terms on the right-hand side, in order to obtain $g^{ab}g_{ab,sss}$ at $s=0$. We have, at $s=0$,
\begin{align*}
    -\frac{3}{4}g^{ab}_{,s}g_{ab,ss}&=\frac{3}{4}g^{ac}g^{bd}g_{cd,s}g_{ab,ss}
    =\frac{3}{2}\frac{N_s}{N_0}g^{ab}g_{ab,ss}
    =6(n-1)\frac{N_s^3}{N_0^3}
\end{align*}
and
\begin{align*}
    -\frac{1}{4}g^{ab}_{,ss}g_{ab,s}&=\frac{1}{2}\frac{N_s}{N_0}g_{ab}\left(g^{ac}g^{bd}g_{cd,s}\right)_s\\
    &=\frac{1}{2}\frac{N_s}{N_0}g_{ab}\left(g^{ac}_{,s}g^{bd}g_{cd,s}+g^{ac}g^{bd}_{,s}g_{cd,s}+g^{ac}g^{bd}g_{cd,ss}\right)\\
    &=\frac{1}{2}\frac{N_s}{N_0}g_{ab}\left(-2g^{ae}g^{cf}g_{ef,s}g^{bd}g_{cd,s}+g^{ac}g^{bd}g_{cd,ss}\right)\\
    &=\frac{1}{2}\frac{N_s}{N_0}g_{ab}\left(-2g^{ae}g^{cf}g_{ef}g^{bd}g_{cd}+g^{ac}g^{bd}g_{cd}\right)\frac{4N_s^2}{N_0^2}\\
    &=\frac{1}{2}\frac{N_s}{N_0}g_{ab}\left(-g^{ab}\right)\frac{4N_s^2}{N_0^2}
    =-2(n-1)\frac{N_s^3}{N_0^3}.
\end{align*}
Putting everything together, we obtain, at $s=0$,
\begin{align*}
    \frac{1}{2}g^{ab}g_{ab,sss}&=-\mathrm{Ric}_{ss,s}-\frac{3}{4}g^{ab}_{,s}g_{ab,ss}-\frac{1}{4}g^{ab}_{,ss}g_{ab,s}\\
    &=-n(n-1)\frac{N_s^3}{N_0^3}+6(n-1)\frac{N_s^3}{N_0^3}-2(n-1)\frac{N_s^3}{N_0^3}
    =-(n-4)(n-1)\frac{N_s^3}{N_0^3}.
\end{align*}
Returning to \eqref{barRs_gabgabsss}, we obtain, at $s=0$,
\begin{align*}
    \bar R_s&=g^{ab}\mathrm{Ric}_{ab,s}+\frac{1}{2}g^{ab}g_{ab,sss}-6(n-1)\frac{N_s^3}{N_0^3}\\
    &=-(n-2)(n-1)\frac{N_s^3}{N_0^3}-(n-4)(n-1)\frac{N_s^3}{N_0^3}-6(n-1)\frac{N_s^3}{N_0^3}
    =-2n(n-1)\frac{N_s^3}{N_0^3},
\end{align*}
and substituting into \eqref{Ricabs_1}, at $s=0$,
\[
\mathrm{Ric}_{ab,s}+\frac{1}{2}g_{ab,sss}=g_{ab}\left(\frac{\bar R_s}{n-1}+6\frac{N_s^3}{N_0^3}\right)=-2(n-3)\frac{N_s^3}{N_0^3}g_{ab}.
\]

Finally, we differentiate \eqref{eq:3_GCC} with respect to $s$ and evaluate at $s=0$. Since $N$ and $N_s$ are constant along $\Sigma$, the terms containing tangential derivatives of $N$ or of $N_s$ vanish, and we get
\[
N_s\mathrm{Ric}_{ab}+N_0\mathrm{Ric}_{ab,s}=\frac{1}{2}g_{ab,ss}N_s+\frac{1}{2}g_{ab,s}N_{ss}.
\]
Substituting the values found above, we obtain, at $s=0$,
\begin{align*}
    \mathrm{Ric}_{ab,s}&=-\frac{N_s}{N_0}\mathrm{Ric}_{ab}+\frac{1}{2}g_{ab,ss}\frac{N_s}{N_0}+\frac{1}{2}g_{ab,s}\frac{N_{ss}}{N_0}\\
    &=-\frac{N_s^3}{N_0^3}g_{ab}+2\frac{N_s^3}{N_0^3}g_{ab}-(n-1)\frac{N_s^3}{N_0^3}g_{ab}
    =-(n-2)\frac{N_s^3}{N_0^3}g_{ab}.
\end{align*}
Comparing with the previous identity, we conclude that
\[
\frac{1}{2}g_{ab,sss}=-(n-4)\frac{N_s^3}{N_0^3}g_{ab},
\]
which, for $n=3$, is the claimed formula.
\end{demonstracao}

\begin{observacao}\label{rem:PS_alln}
The computation above can be carried out in every dimension. Write $\lambda=N_s/N_0$. Since $g_{ab,s}=2\lambda g_{ab}$ along $\Sigma$ with $\lambda$ constant, and the Ricci tensor is invariant under constant rescalings of the metric, we have $\widebar{\mathrm{Ric}}_{ab,s}=0$ at $s=0$ in every dimension. Differentiating \eqref{eq:Ric_3} and \eqref{eq:3_GCC} with respect to $s$ and using the values of $g_{ab,s}$, $g_{ab,ss}$, $N_s$ and $N_{ss}$ found in the proof of Proposition \ref{prop:PS_C2}, one obtains, at $s=0$ and for every $n\geq3$,
\[
g_{ab,sss}=2(4-n)\lambda\Big(\widebar{\mathrm{Ric}}_{ab}-(n-1)\lambda^2g_{ab}\Big).
\]
If the induced metric of $\Sigma$ is Einstein, then $\widebar{\mathrm{Ric}}_{ab}=n\lambda^2g_{ab}$ at $s=0$, since $\bar R=n(n-1)\lambda^2$, and this reduces to $g_{ab,sss}=2(4-n)\lambda^3g_{ab}$, in agreement with Proposition \ref{prop:PS_n3} for $n=3$. 
\end{observacao}


\section*{Declaration of generative AI use}
The authors used Claude (Anthropic) for language editing, for help with the literature, and as an aid in checking some of the mathematical arguments. All results and proofs were verified by the authors, who take full responsibility for the content.

\section*{Funding}
A. Freitas was partially supported by the Brazilian National Council for Scientific and Technological Development (CNPq), under Grants No. 308141/2025-3 and No. 406078/2025-4. He also acknowledges support from the Paraíba State Research Foundation (FAPESQ), Brazil, Grant 2453/2026. This study was financed, in part, by the São Paulo Research Foundation (FAPESP), Brazil, Process Number 2026/10743-0.

\section*{Acknowledgments}
Part of this work was initiated by E. Rodrigues during his Master's studies at the Universidade Federal da Para\'iba (UFPB), completed in July 2025, and subsequently extended as part of his doctoral research, also at UFPB.

A. Freitas wishes to thank IME/USP and IMECC/UNICAMP for the stimulating scientific environment and support provided during the development of part of this work. In particular, he is grateful to Paolo Piccione and Lino Grama for their warm hospitality and constant encouragement.


\begin{thebibliography}{99}

\bibitem{AM17} V. Agostiniani and L. Mazzieri, \emph{On the geometry of the level sets of bounded static potentials}, Comm. Math. Phys. \textbf{355} (2017), 261--301.

\bibitem{Anderson00} M. T. Anderson, \emph{On the structure of solutions to the static vacuum Einstein equations}, Ann. Henri Poincar\'e \textbf{1} (2000), 995--1042.

\bibitem{ALL} M. Andrade, B. Leandro and R. Lousa, \emph{On the geometry of electrovacuum spaces in higher dimensions}, Ann. Henri Poincar\'e \textbf{24} (2023), 3153--3184.

\bibitem{Anselli} A. Anselli, \emph{Bach and Einstein's equations in presence of a field}, Int. J. Geom. Methods Mod. Phys. \textbf{18} (2021), no. 5, 2150077.

\bibitem{ACRA} R. Avalos, A. Cogo and A. Royo Abrego, \emph{Regularity of conformal structures on closed 3-manifolds}, preprint, arXiv:2511.00178 (2025).

\bibitem{Bartnik} R. Bartnik, \emph{The mass of an asymptotically flat manifold}, Comm. Pure Appl. Math. \textbf{39} (1986), 661--693.


\bibitem{BCC} S. Borghini, C. Cederbaum and A. Cogo, \emph{Black hole and equipotential photon surface uniqueness in four-dimensional asymptotically flat electrostatic electro-vacuum spacetimes}, Ann. Henri Poincar\'e \textbf{26} (2025), no. 11, 3963--4019.

\bibitem{BMuA} G. L. Bunting and A. K. M. Masood-ul-Alam, \emph{Nonexistence of multiple black holes in asymptotically Euclidean static vacuum space-time}, Gen. Relativity Gravitation \textbf{19} (1987), 147--154.

\bibitem{Ced} C. Cederbaum, \emph{Uniqueness of photon spheres in static vacuum asymptotically flat spacetimes}, in: Complex Analysis and Dynamical Systems VI, Part 1, Contemp. Math. \textbf{667}, Amer. Math. Soc., Providence, RI, 2015, 86--99.

\bibitem{CCLdS} C. Cederbaum, A. Cogo, B. Leandro and J. P. dos Santos, \emph{Uniqueness of static vacuum asymptotically flat black holes and equipotential photon surfaces in $n+1$ dimensions \`a la Robinson}, arXiv:2403.14422 (2024).

\bibitem{CGelectro} C. Cederbaum and G. J. Galloway, \emph{Uniqueness of photon spheres in electro-vacuum spacetimes}, Classical Quantum Gravity \textbf{33} (2016), 075006.

\bibitem{CG} C. Cederbaum and G. J. Galloway, \emph{Uniqueness of photon spheres via positive mass rigidity}, Comm. Anal. Geom. \textbf{25} (2017), 303--320.

\bibitem{CGequi} C. Cederbaum and G. J. Galloway, \emph{Photon surfaces with equipotential time slices}, J. Math. Phys. \textbf{62} (2021), 032504.

\bibitem{CJVM} C. Cederbaum, S. Jahns and O. Vi\v{c}\'anek Mart\'inez, \emph{On equipotential photon surfaces in (electro-)static spacetimes of arbitrary dimension}, arXiv:2311.17509 (2023).

\bibitem{Chrusciel99} P. T. Chru\'sciel, \emph{The classification of static vacuum space-times containing an asymptotically flat spacelike hypersurface with compact interior}, Classical Quantum Gravity \textbf{16} (1999), 661--687.

\bibitem{Chrusciel05} P. T. Chru\'sciel, \emph{On analyticity of static vacuum metrics at non-degenerate horizons}, Acta Phys. Polon. B \textbf{36} (2005), 17--26.

\bibitem{CCH} P. T. Chru\'sciel, J. Lopes Costa and M. Heusler, \emph{Stationary black holes: uniqueness and beyond}, Living Rev. Relativ. \textbf{15} (2012), 7.

\bibitem{CVE} C.-M. Claudel, K. S. Virbhadra and G. F. R. Ellis, \emph{The geometry of photon surfaces}, J. Math. Phys. \textbf{42} (2001), 818--838.

\bibitem{Corvino} J. Corvino, \emph{Scalar curvature deformation and a gluing construction for the Einstein constraint equations}, Comm. Math. Phys. \textbf{214} (2000), 137--189.

\bibitem{CLS} T. Cruz, V. Lima and A. de Sousa, \emph{Min-max minimal surfaces, horizons and electrostatic systems}, J. Differential Geom. \textbf{128} (2024), no. 2, 583--637; doi:10.4310/jdg/1727712890.


\bibitem{FLRS} A. Freitas, B. Leandro, E. Ribeiro Jr and G. Sabo, \emph{Geometric inequalities for electrostatic systems with boundary}, Class. Quantum Grav. \textbf{43} (2026), no. 3, 035003; doi:10.1088/1361-6382/ae3a2f.

\bibitem{GIS} G. W. Gibbons, D. Ida and T. Shiromizu, \emph{Uniqueness and non-uniqueness of static vacuum black holes in higher dimensions}, Progr. Theoret. Phys. Suppl. \textbf{148} (2002), 284--290; doi:10.1143/PTPS.148.284.


\bibitem{Hwang} S. Hwang, \emph{A rigidity theorem for Ricci flat metrics}, Geom. Dedicata \textbf{71} (1998), 5--17.

\bibitem{Israel} W. Israel, \emph{Event horizons in static vacuum space-times}, Phys. Rev. \textbf{164} (1967), 1776--1779.


\bibitem{KP} K. Kr\"oncke and O. L. Petersen, \emph{The asymptotic expansion of the spacetime metric at the event horizon}, Ann. Henri Poincar\'e \textbf{26} (2025), 2315--2353; doi:10.1007/s00023-024-01488-1; arXiv:2110.14619.

\bibitem{LeeLeFloch} D. A. Lee and P. G. LeFloch, \emph{The positive mass theorem for manifolds with distributional curvature}, Comm. Math. Phys. \textbf{339} (2015), 99--120.

\bibitem{LeeRiem} J. M. Lee, \emph{Introduction to Riemannian Manifolds}, 2nd ed., Graduate Texts in Mathematics \textbf{176}, Springer, Cham, 2018.

\bibitem{LeeSmooth} J. M. Lee, \emph{Introduction to Smooth Manifolds}, 2nd ed., Graduate Texts in Mathematics \textbf{218}, Springer, New York, 2013.

\bibitem{MzHRS} H. M\"uller zum Hagen, D. C. Robinson and H. J. Seifert, \emph{Black holes in static vacuum space-times}, Gen. Relativity Gravitation \textbf{4} (1973), 53--78.

\bibitem{Reiris17} M. Reiris, \emph{On static solutions of the Einstein-scalar field equations}, Gen. Relativ. Gravit. \textbf{49} (2017), no. 3, 46.

\bibitem{Robinson} D. C. Robinson, \emph{A simple proof of the generalization of Israel's theorem}, Gen. Relativity Gravitation \textbf{8} (1977), 695--698.

\bibitem{Robinson09} D. C. Robinson, \emph{Four decades of black hole uniqueness theorems}, in: The Kerr Spacetime (D. L. Wiltshire, M. Visser and S. M. Scott, eds.), Cambridge University Press, Cambridge, 2009.

\bibitem{SY} R. Schoen and S.-T. Yau, \emph{On the proof of the positive mass conjecture in general relativity}, Comm. Math. Phys. \textbf{65} (1979), 45--76. 


\bibitem{Witten} E. Witten, \emph{A new proof of the positive energy theorem}, Comm. Math. Phys. \textbf{80} (1981), 381--402. 

\end{thebibliography}
\end{document}